\documentclass[twocolumn]{aastex701}

\usepackage{amsmath}
\usepackage{placeins}
\usepackage{comment}
\usepackage{multirow}
\usepackage{xcolor} 
\newcommand{\Msun}{\rm M_{\odot}}
\newcommand{\kms}{\rm km~s^{-1}}

\begin{document}

\title{Identification of Ultra Diffuse Galaxies in A3128 with the Nancy Grace Roman Space Telescope}

\correspondingauthor{Sungsoon Lim}
\email{slim@kangwon.ac.kr}

\author[0000-0002-9254-144X]{Jubee Sohn}
\affiliation{Astronomy Program Department of Physics and Astronomy, Seoul National University, 1 Gwanak-ro, Gwanak-gu, Seoul 08826, Republic of Korea}
\affiliation{SNU Astronomy Research Center, Seoul National University, Seoul 08826, Republic of Korea}
\email{jubee.sohn@snu.ac.kr}

\author[0000-0002-5049-4390]{Sungsoon Lim}
\affiliation{Division of Science Education, Kangwon National University, Chuncheon 24341, Korea}
\affiliation{Kangwon National University Research Institute for Mathematical Sciences, Chuncheon 24341, Korea}
\email{slim@kangwon.ac.kr}

\author[0000-0003-2713-6744]{Myung Gyoon Lee}
\affiliation{Astronomy Program Department of Physics and Astronomy, Seoul National University, 1 Gwanak-ro, Gwanak-gu, Seoul 08826, Republic of Korea}
\affiliation{SNU Astronomy Research Center, Seoul National University, Seoul 08826, Republic of Korea}
\email{mglee@snu.ac.kr}

\author[0000-0002-5857-5136]{Taehyun Kim}
\affil{Department of Astronomy, Yonsei University, 50 Yonsei-ro, Seodaemun-gu, Seoul 03722, Republic of Korea}
\email{tkim.astro@gmail.com}

\author[0009-0009-4334-5598]{Jong-In Park}
\affiliation{Astronomy Program Department of Physics and Astronomy, Seoul National University, 1 Gwanak-ro, Gwanak-gu, Seoul 08826, Republic of Korea}
\affiliation{SNU Astronomy Research Center, Seoul National University, Seoul 08826, Republic of Korea}
\email{jongin.park@snu.ac.kr}

\author[0009-0001-3758-9440]{Taewan Kim}
\affiliation{Astronomy Program Department of Physics and Astronomy, Seoul National University, 1 Gwanak-ro, Gwanak-gu, Seoul 08826, Republic of Korea}
\affiliation{SNU Astronomy Research Center, Seoul National University, Seoul 08826, Republic of Korea}
\email{ktw8517@snu.ac.kr}

\author[0000-0003-1187-4240]{Intae Jung}
\affiliation{Department of Astronomy and Space Science, Chungbuk National University, Cheongju, 28644, Republic of Korea}
\email{ijung@cbnu.ac.kr}

\author[0000-0003-4847-7492]{Yiseul Jeon}
\affiliation{Division of Science Education, Kangwon National University, Chuncheon 24341, Korea}
\email{yjeonwik@gmail.com}

\begin{abstract}
We present the first census of ultra-diffuse galaxies (UDGs) in the field of the galaxy cluster Abell 3128 (A3128, $z = 0.0599$), based on commissioning observations with the Wide Field Instrument of the Nancy Grace Roman Space Telescope. The images cover 1756 arcmin$^{2}$ in five bands from F062 to F213. We search for diffuse galaxies in stacked images of the five bands and measure their structure with S\'ersic fits. We select 833 candidates that either satisfy fixed limits in central surface brightness and effective radius ($\mu_{0} >$ 23.5 mag arcsec$^{-2}$ in F062 and $r_e > 1.5$ kpc) or are outliers from the mean scaling relations of surface brightness and size with luminosity. We visually inspect all candidates and obtain a final sample of 268 UDGs. If they are at the distance of A3128, the UDGs have a median effective radius of 1.76 kpc, a median stellar mass of $10^{7.4}~\Msun$, and nearly exponential light profiles with a median S\'ersic index of 0.86. They are as large as cluster members that are more than 10 times more massive. Within $15\arcmin$ (1.0 Mpc) of the cluster center, we find an excess of $108 \pm 17$ UDGs over the outer parts of the field, about 70\% of the UDGs in this region. The radial distribution of the UDGs is indistinguishable from that of the spectroscopic members, and we find no evidence for an additional concentration toward the center. Spectroscopy is required to confirm the membership of individual galaxies. These results demonstrate the capability of Roman to study UDGs across entire nearby clusters.
\end{abstract}

\section{Introduction} \label{sec:intro}

Ultra-diffuse galaxies (UDGs) combine the stellar masses of dwarf galaxies with effective radii comparable to those of much more luminous systems. Large galaxies of very low surface brightness had already been reported in clusters and in the field several decades earlier (e.g., \citealp{Sandage1984,Impey1988,Bothun1991,Dalcanton1997}). They were recognized as a distinct observational class in the Coma cluster, with central surface brightnesses of $\mu(g,0) \gtrsim 24$ mag arcsec$^{-2}$ and effective radii of $R_{\rm eff} \gtrsim 1.5$ kpc \citep{vanDokkum2015}. UDGs are now known in a wide range of environments, including galaxy clusters (e.g., \citealp{Koda2015,Mihos2015,Munoz2015,vanderBurg2016,Prole2019a,Lee2020}), galaxy groups (e.g., \citealp{Merritt2016,Roman2017,vanderBurg2017,Marleau2021}), and the field (e.g., \citealp{MartinezDelgado2016,Leisman2017,Prole2019b,Barbosa2020}).

Over the past decade, imaging, spectroscopy, and \ion{H}{1} surveys have revealed considerable diversity among UDGs. Field UDGs are predominantly blue and star-forming \citep{Prole2019b}, and some isolated systems retain substantial \ion{H}{1} reservoirs \citep{Leisman2017}, whereas most UDGs in Coma lie on the red sequence \citep{Koda2015,Alabi2020}. Structurally, many UDGs are consistent with the diffuse end of the dwarf galaxy population \citep{Marleau2021,Zoller2024}, although a small fraction have stellar populations expected of ``failed'' galaxies that ceased forming stars early \citep{FerreMateu2023}. Their globular cluster (GC) systems range from nearly absent in gas-rich field UDGs \citep{Jones2023} to rich in some cluster UDGs \citep{Lim2018,Lim2020}. The inferred dark matter content is similarly diverse, from the reported deficiency in NGC~1052-DF2 \citep{vanDokkum2018} to possible overmassive halos in GC-rich UDGs \citep{Forbes2024}.

Nearby clusters illustrate this diversity in detail. Coma hosts hundreds of UDGs \citep{Koda2015,Bautista2023}, and those studied spectroscopically are generally old and metal-poor \citep{Gu2018,RuizLara2018}. In Virgo, GC spectroscopy has provided dynamical masses for individual UDGs \citep{Beasley2016,Toloba2018}. The velocity dispersions of the GC systems of 10 Virgo UDGs suggest a wide range of masses, from one galaxy with no detectable dark matter to others in halos as massive as or more massive than that of the Milky Way \citep{Toloba2023}, although contamination by intracluster GCs may inflate some of these estimates \citep{Doppel2024}. Most of the diffuse Virgo galaxies studied also appear to have experienced strong ram-pressure stripping \citep{Junais2022}. In Fornax, the smaller UDGs differ from low-surface-brightness dwarfs only in effective radius, whereas the largest are significantly more elongated \citep{Venhola2017}, and the GC populations imply dwarf-sized halos \citep{Prole2019a}. In Perseus, UDGs host three to four times more GCs than other dwarfs \citep{Saifollahi2025}, and GC-rich UDGs have higher velocity dispersions on average than GC-poor UDGs \citep{Gannon2022}. UDGs have also been studied in other clusters, including Hydra I \citep{LaMarca2022,Doll2026} and Abell 194 \citep{Thuruthipilly2025}.

Proposed formation channels include processes that do not require a cluster, such as formation in high-spin halos \citep{Amorisco2016} and expansion driven by stellar feedback \citep{Chan2018}, as well as transformation within clusters through ram-pressure stripping \citep{Tremmel2020} or tidal stripping and heating \citep{Carleton2019}. Alternatively, some UDGs may be ``failed'' galaxies whose star formation was quenched early, leaving them underluminous for their halo mass. Proposed versions of this scenario range from failed $L^*$ galaxies in Milky Way-mass halos \citep{vanDokkum2015,vanDokkum2016} and dwarf galaxies quenched upon early infall into the cluster \citep{Yozin2015} to ``pure stellar halos'', in which star formation ceased before a substantial disk or bulge could form \citep{Peng2016}. The relative importance of these channels remains uncertain. One model predicts that tidally produced UDGs become more prevalent near cluster centers \citep{Sales2020}, whereas tidal expansion accounts for no more than about 10\% of satellite UDGs in the TNG50 simulation \citep{Benavides2023}. Halo mass estimates suggest that failed $L^*$ galaxies constitute only a small fraction of cluster UDGs (e.g., \citealp{Lee2020}).

Galaxy clusters are critical environments for testing these scenarios, because they can accrete, transform, and destroy UDGs. The number of UDGs increases with host halo mass, but it is unclear whether massive clusters host relatively more or fewer UDGs than less massive systems \citep{vanderBurg2017,Makda2025}. The UDG surface density declines or flattens toward the center in several massive clusters \citep{vanderBurg2016,Wittmann2017,Lee2020}, whereas UDGs in Virgo are centrally concentrated \citep{Lim2020}. Central depletion may indicate tidal disruption, in which case the surviving nuclei could resemble ultra-compact dwarfs (UCDs, \citealp{Bekki2001,Pfeffer2013,Wang2023}). UDGs and UCDs indeed have anticorrelated spatial distributions in the Hubble Frontier Fields clusters \citep{Janssens2019}, but direct evidence for disruption is mixed. Some low-surface-brightness galaxies in the Perseus core appear to be associated with tidal streams \citep{Wittmann2017}, whereas stacked images of Coma UDGs show no tidal distortion \citep{Mowla2017}.

The Nancy Grace Roman Space Telescope (Roman) opens a new era for such studies by combining space-based resolution with a field of view of 0.281 deg$^{2}$ \citep{Akeson2019}, which allows UDGs and their compact nuclei to be examined over cluster scales. Its High Latitude Wide Area Survey will extend low-surface-brightness studies to approximately 4500 deg$^{2}$ \citep{Montes2023}. Early observations of well-characterized clusters are essential for establishing how reliably UDGs and their compact components are recovered in Roman images.

Abell 3128 (hereafter A3128) is well suited to this purpose. It is an unrelaxed cluster \citep{Werner2007} in the Horologium--Reticulum supercluster \citep{Fleenor2005}, with several infalling groups \citep{Rose2002}. Roman observed A3128 during commissioning in October 2026, providing five-band imaging over approximately 0.49 deg$^{2}$. A weak-lensing analysis of these data yielded $M_{200c} = 2.6^{+0.4}_{-0.3} \times 10^{14}\,M_{\odot}$ and a map of the projected mass \citep{Finner2026}, with which the UDG distribution can be compared. At the cluster redshift, 1.5~kpc subtends $1\farcs3$, so UDGs are well resolved in the Roman images.

In this paper, we present the first census of UDGs in A3128 based on Roman Wide Field Instrument (WFI) imaging. We identify 268 UDG candidates within 37 arcmin ($\sim2.0~R_{200}$) from the cluster center. We derive the photometric properties of the A3128 UDGs, including their sizes, brightnesses, and spatial distribution within the cluster. Section \ref{sec:data} describes the Roman data and their processing. Section \ref{sec:photometry} presents source detection, photometry, and structural measurements with SourceXtractor++, together with the search for diffuse galaxies and their S\'ersic fits. Section \ref{sec:udg} describes our UDG identification. Section \ref{sec:prop} presents the structural properties, stellar masses, and the spatial distribution of the UDGs. Section \ref{sec:discussion} discusses these results in the context of UDG formation scenarios and the dynamical state of A3128, and Section \ref{sec:conclusion} summarizes our conclusions. Throughout this paper, we adopt a flat $\Lambda$CDM cosmology with $H_{0}=70$~km~s$^{-1}$~Mpc$^{-1}$, $\Omega_{m}=0.3$, and $\Omega_{\Lambda} = 0.7$. We also adopt the cluster redshift $z=0.0599$ (i.e., the distance modulus is 37.14); at this distance, $1\arcsec$ corresponds to 1.157 kpc. 

\section{Data} \label{sec:data}

We use imaging of the galaxy cluster A3128 obtained with the WFI on the Roman \citep{Spergel2015} during commissioning (program ID: 1061). The observations were taken in October 2026 in five filters: F062 (6200 \AA), F106 (10600 \AA), F146 (14600 \AA), F158 (15800 \AA), and F213 (21300 \AA). Individual exposures have effective exposure times of 224.5 s in F062, 151.8 s in F146, and 192.9 s in F106, F158, and F213. Table \ref{tab:obs} lists the exposure time for each band. 

We analyze the Level 3 coadded images produced by the Roman Science Operations Center with the \texttt{romancal} pipeline. The pipeline matches the background levels of the individual exposures and resamples them with inverse-variance weights onto a tangent-plane grid with a pixel scale of $0\farcs055$. The coadds are divided into skycells of $5000\times5000$ pixels ($4\farcm58$ on a side); adjacent skycells overlap by $\sim11\arcsec$. The pixel values are in units of MJy sr$^{-1}$, corresponding to an AB zero point of 26.770 for the sum of the pixel values. All magnitudes in this paper are in the AB system \citep{Oke1983}. 

\begin{figure}
\centering
\includegraphics[width=0.45\textwidth]{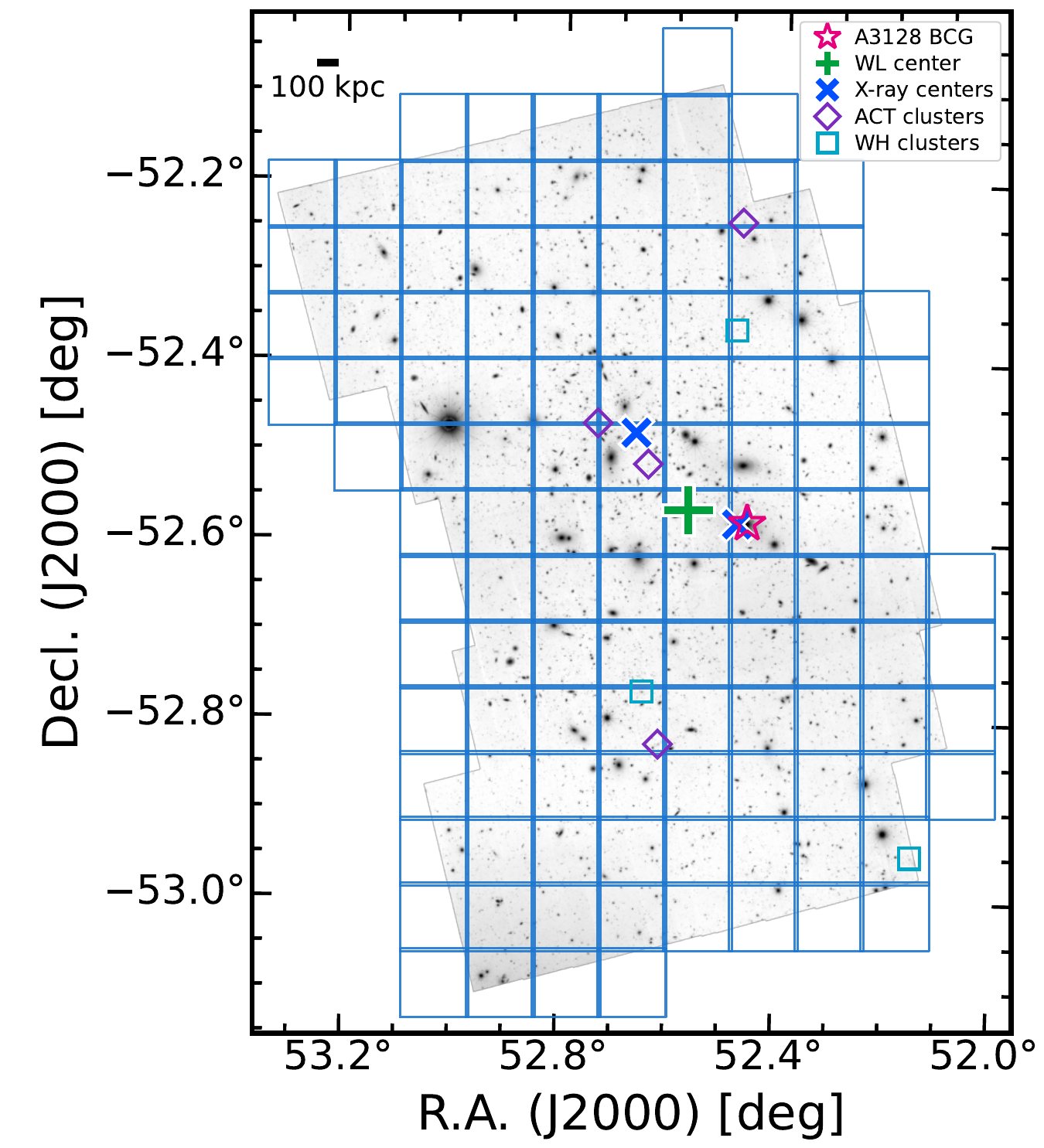} 
\caption{F062 coadded image of A3128 obtained with the Roman WFI (program ID 1061). Boxes indicate the skycells used to identify ultra-diffuse galaxies. The star marks the location of the BCG of A3128. Blue crosses mark the X-ray centers \citep{Werner2007}, and the green plus sign marks the weak-lensing center \citep{McCleary2015}. Diamonds and squares mark clusters from the ACT \citep{ACT2026} and WH \citep{Wen2024} cluster catalogs, respectively. }
\label{fig:spatial}
\end{figure}

Figure \ref{fig:spatial} displays the Roman WFI image (F062 band) of the A3128 field. The overlaid boxes indicate the skycells that have all five-band coverage. The image consists of 590 coadds of 118 distinct skycells, all processed with \texttt{romancal} version 1.2.0 and available in all five filters. They cover a total of 1756~arcmin$^{2}$. 

We additionally compile spectroscopic redshifts for 715 galaxies in the Roman field from the NASA/IPAC Extragalactic Database (NED). Most of the redshifts come from the WINGS (252; \citealp{Cava2009}) and OmegaWINGS (224; \citealp{Moretti2017}) spectroscopic surveys. The remaining redshifts are from \citet{Colless1987}, \citet{Loveday1996}, \citet{Caldwell1997}, \citet{Katgert1998}, \citet{Rose2002}, \citet{Smith2004}, \citet{Bettoni2006}, \citet{Martini2007}, \citet{Jones2009}, \citet{Sifon2013}, \citet{Sifon2016}, and \citet{Bayliss2017}. The median redshift uncertainty is $48~\kms$. The spectroscopic catalog is $\sim 90\%$ complete for galaxies with $m_{\rm F062} < 18$, but the completeness drops to $\sim 40\%$ at $18 < m_{\rm F062} < 20$. Because the redshifts come from surveys with different target selections, the completeness may also vary across the field.

We then identify 391 spectroscopic members of A3128 as galaxies with $|c(z - z_{\rm cl})|/(1 + z_{\rm cl}) < 2000~\kms$, where $z_{\rm cl} = 0.0599$. All spectroscopic members are detected in all five Roman bands. None of the UDGs has a spectroscopic redshift.

\begin{deluxetable*}{lccccc}
\tablecaption{Five-band Roman WFI Imaging of A3128 \label{tab:obs}}
\tablehead{
\colhead{Filter} & \colhead{Single Exposure} & \colhead{Median Coadd Exposure} & \colhead{Coadd Exposure Range} & \colhead{PSF FWHM$^{1}$} & \colhead{$5\sigma$ Depth$^{2}$} \\
\colhead{} & \colhead{(s)} & \colhead{(s)} & \colhead{(s)} & \colhead{(arcsec)} & \colhead{(AB mag)}}
\startdata
F062 & 224.5 & 3314 & 893--7076 & 0.149 & $27.98^{+0.30}_{-0.41}$ \\
F106 & 192.9 & 1424 & 384--3040 & 0.151 & $27.27^{+0.32}_{-0.39}$ \\
F146 & 151.8 & 1120 & 302--2392 & 0.175 & $27.69^{+0.29}_{-0.35}$ \\
F158 & 192.9 & 1423 & 384--3040 & 0.180 & $27.24^{+0.29}_{-0.38}$ \\
F213 & 192.9 & 1423 & 384--3040 & 0.214 & $26.08^{+0.37}_{-0.33}$ \\
\enddata
\tablenotetext{1}{The PSF FWHM is the median of the empirical PSFs.}
\tablenotetext{2}{The depth indicates the $5\sigma$ limit in a $0\farcs5$ diameter aperture, measured from the scatter of fluxes in empty apertures and without an aperture correction; we list the median and the 16th--84th percentile range of the skycells.}
\end{deluxetable*}

\section{Photometry} \label{sec:photometry}

We derive the photometry and structure of sources in the A3128 field in four steps. We first detect sources in a combined five-band image and measure their fluxes in each band with SourceXtractor++ (hereafter SE++; \citealp{Bertin2020, Bertin2022}) in Section \ref{sec:detection}. Empirical point-spread functions (PSFs) are then constructed and used to separate point sources from galaxies (Section \ref{sec:PSF}). In Setion \ref{sec:gal}, we present the galaxy photometry. Finally, we derive two-dimensional S\'ersic models of galaxies and measure their F062-band fluxes in Section \ref{sec:structure}.

\subsection{Source Detection and Multiband Photometry} \label{sec:detection}

We first generate the detection image for each skycell. For the detection image, we subtract a sigma-clipped sky level from each band and combine the five bands with inverse-variance weights. The pipeline weights include only the read noise, so we first rescale them to match the observed scatter of the sky. 

We run SE++ on this image with a detection threshold of $2.5\sigma$, a minimum area of 9 pixels, and a Gaussian filter with an FWHM of 2 pixels. The background is estimated on a mesh of 512 pixels ($28\arcsec$) with a $3\times3$ median filter; smaller meshes subtract the extended light of the brightest cluster galaxy. We deblend sources with 64 thresholds and a minimum contrast of $10^{-5}$ to recover faint galaxies in the halos of bright ones.

We measure fluxes in each band at the positions and within the apertures defined by the detection image. Because we identify the sources in the detection image, no additional matching process is required. We first measure the total magnitudes (i.e., AUTO magnitudes) in elliptical apertures \citep{Kron1980} with a Kron factor of 2.5 and a minimum radius of 3.5. We also measure fluxes in circular apertures with diameters of $0\farcs2$--$3\farcs0$ and the radii enclosing 20\%, 50\%, 80\%, and 90\% of the AUTO flux. 

The flux uncertainties reported by SE++ are too small because they assume that the noise in each pixel is independent. In a coadd, the signal of one detector pixel is shared among several adjacent output pixels, so neighboring pixels fluctuate together. These correlated fluctuations do not cancel as effectively as independent ones when we sum the flux in an aperture, and the true noise is larger than SE++ estimates.

We therefore measure the noise directly from the coadd images. In each image, we place up to 4000 circular apertures at random positions that contain no detected sources. These apertures contain only background, and their fluxes would all be the same if there were no noise. The scatter of their fluxes is thus the actual background uncertainty for an aperture of that size. We repeat this measurement for eight aperture diameters $D$ from $0\farcs2$ to $3\farcs0$, and define the correction factor $k(D)$ as the ratio of the measured scatter to the background uncertainty from SE++. The median $k$ is $\sim1.8$ for $D=0\farcs2$ and rises to 4.0--5.2 for $D=3\farcs0$, depending on the band. The factor increases with aperture size because larger apertures contain more pairs of correlated pixels, and because they are more sensitive to large-scale variations in the background and to undetected faint sources.

The corrected uncertainty of a flux $F$ is:
\begin{equation}
\sigma_F^{2} = k^{2}\,\sigma_{\rm bkg}^{2} + \frac{F}{g},
\end{equation}
where $\sigma_{\rm bkg}$ is the background uncertainty from SE++ and $g$ is the effective gain. The second term is the Poisson noise of the source itself, to which we do not apply the correction. For AUTO magnitudes, we interpolate $k(D)$ to the size of each AUTO aperture. For PSF magnitudes, we multiply the total uncertainty by the value of $k$ for $D=0\farcs3$. We consider a source detected in a band if the signal-to-noise ratio based on the corrected uncertainties is at least 3 in either the PSF flux or the $0\farcs5$ aperture flux.

There are sources in the overlap regions of adjacent skycells. We thus match them by position and include them only once in our photometric catalog. The final catalog contains 848,762 sources; 401,437 are detected in all five bands. 

\subsection{PSF Construction and Point Sources} \label{sec:PSF}

We construct an empirical PSF for each band and skycell from stars in the same image. We first select the point source candidates independently in each band, using the half-light radii ($r_{50}$) and AUTO magnitudes measured in the coadded image of that band. In the $r_{50}$--magnitude plane, point sources form a narrow horizontal sequence, the stellar locus. We define $r_{50,\star}$ as the median $r_{50}$ of the sources on this sequence with AUTO magnitudes between 16 and 23.5, measured separately for each band and skycell.

We then select a source as a PSF star if it satisfies all of the following conditions: (1) its $r_{50}$ is within 12\% of $r_{50,\star}$; (2) its AUTO magnitude is between 16.5 and 24; (3) its elongation, the ratio of the major to the minor axis, is below 1.3; (4) it has no neighbor within $2\arcsec$ that is brighter than the star or less than 3~mag fainter; and (5) the image has valid data over the full area of the PSF model around it. The first and third conditions remove galaxies, the second removes the brightest stars and sources with low signal-to-noise ratios, and the fourth removes stars contaminated by the light of other sources.

We combine the selected stars into a PSF model with \texttt{photutils} \citep{Bradley2026}. The models cover $61\times61$ pixels ($3\farcs4$) and are oversampled by a factor of two. The median number of stars per PSF is 24--31, depending on the band. When a skycell contains fewer than eight suitable stars or yields a PSF with a noisy core, we adopt the PSF of the nearest skycell with a reliable model. This applies to 126 of the 585 combinations of band and skycell. The median FWHM increases from $0\farcs149$ in F062 to $0\farcs214$ in F213 (Table~\ref{tab:obs}).

SE++ is then run a second time to fit the PSF model to every source. We classify sources with F158 PSF magnitudes brighter than 25 mag as point sources if their half-light radii are within 25\% of the stellar locus and their differences between the PSF and AUTO magnitudes agree with the median difference of the PSF stars within $\sqrt{0.1^2+(3\sigma)^2}$~mag, where $\sigma$ is the uncertainty in the difference. PSF magnitudes are used for point sources. 

\subsection{Galaxy Photometry} \label{sec:gal}

\begin{figure*}
\centering
\includegraphics[width=0.95\textwidth]{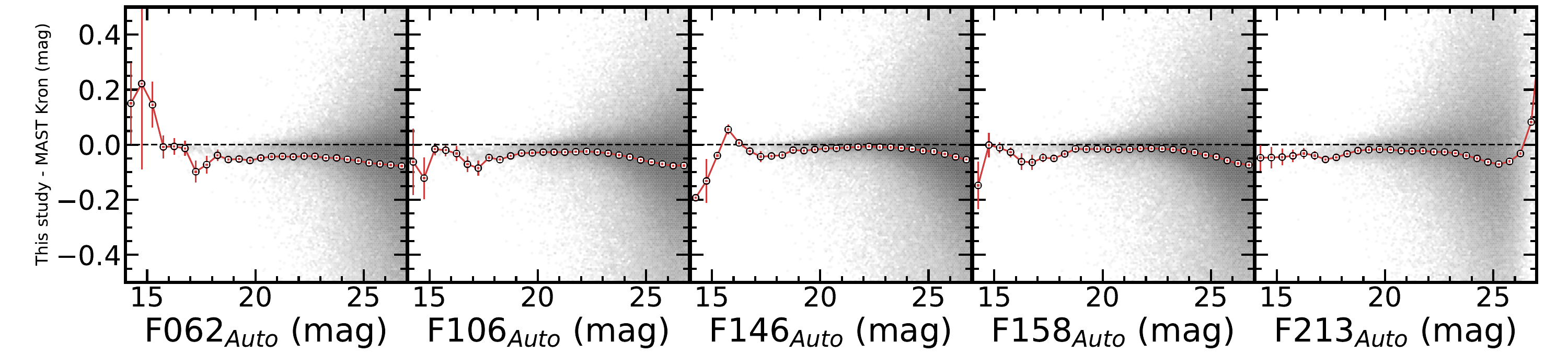} 
\caption{Comparisons between the MAST Kron magnitudes and our AUTO magnitudes in five Roman bands (background density maps). Red circles show the median differences for extended sources as a function of magnitude. }
\label{fig:phot_comp}
\end{figure*}

Throughout the paper, we use the AUTO magnitudes for galaxies. We first check the sanity of our photometry for extended sources with the objects included in the official source catalogs from the Mikulski Archive for Space Telescopes (MAST). For this sanity check, we select galaxies that have either a spectroscopic redshift or a counterpart in the Legacy Survey Data Release (DR) 10 \citep{Dey2019}. 

Figure \ref{fig:phot_comp} compares our AUTO magnitudes for galaxies with the Kron magnitudes in the MAST catalog in five bands. The two measurements are independent in both detection and aperture definition, because the official catalogs detect sources separately in each band. For sources that are not point-like, the MAST magnitudes are slightly fainter by a median of 0.01--0.05~mag at 20--24~mag, depending on the band, and by 0.03--0.07~mag at 25--26~mag. The scatter increases from 0.06--0.09~mag at 20--21~mag to 0.13--0.16~mag at 25--26~mag, except in F213, where it reaches 0.27~mag.

\begin{figure}
\centering
\includegraphics[width=0.48\textwidth]{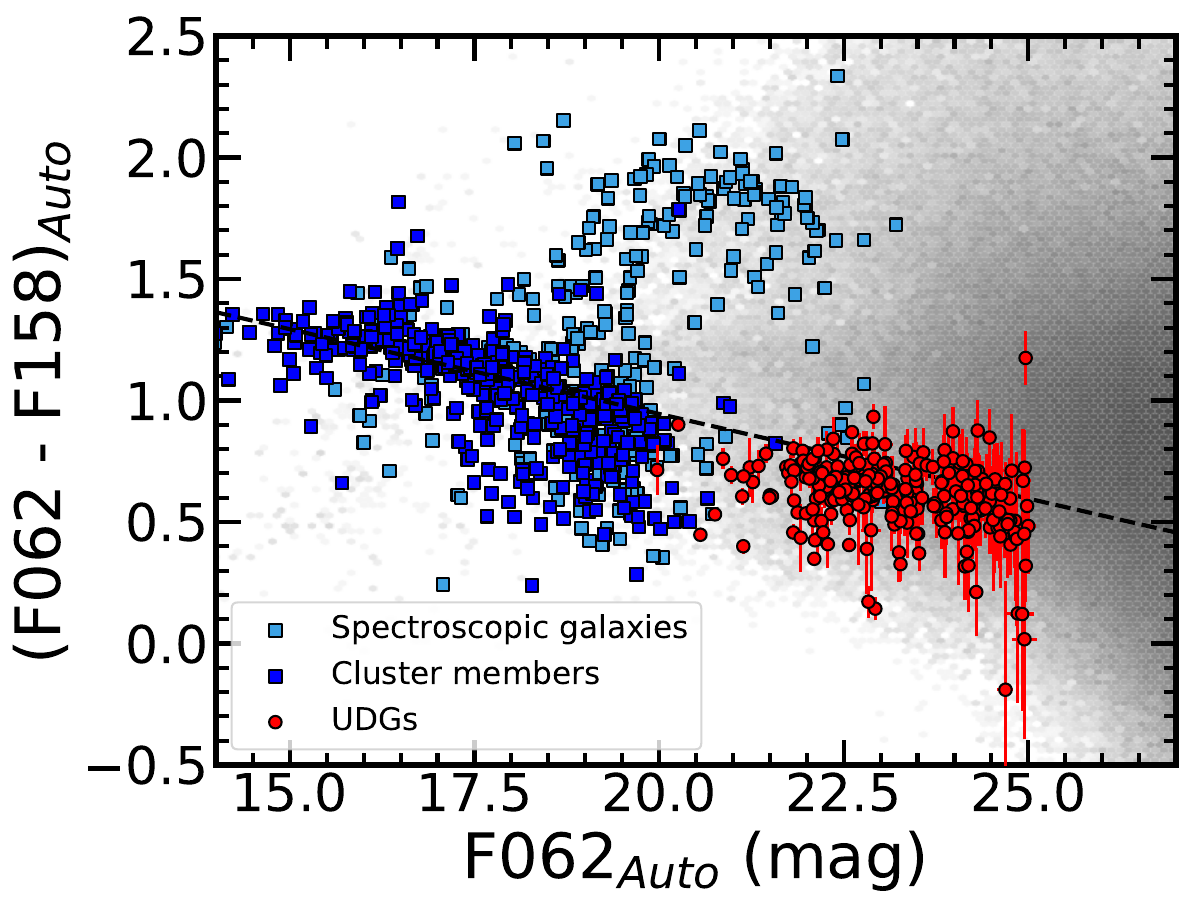} 
\caption{(F062 -- F158) vs. F062 color–magnitude diagram of the A3128 field. The background density map shows the distribution of all galaxies. Light blue and dark blue squares mark galaxies with spectroscopic redshifts and spectroscopically identified members, respectively. Black dashed line indicates the red sequence of A3128 from a linear fit to the spectroscopic members. Red circles show the ultra-diffuse galaxies (Section \ref{sec:udg}). }
\label{fig:cmd}
\end{figure}

We next show the (F062 - F158) color versus F062-band magnitude diagram of galaxies in Figure \ref{fig:cmd}. The light blue squares mark the objects with spectroscopic redshifts, and the dark blue squares indicate the spectroscopically identified members. The black dashed line shows the red sequence we determined based on a linear fit to the spectroscopic members. Red circles indicate the UDG candidates we identify (see Section \ref{sec:udg}). 

\subsection{Search for Diffuse Galaxies and Structural Parameters} \label{sec:structure}

The galaxy catalog we constructed using SE++ provides a useful basis, but it also includes many fragments of galaxies and diffraction spikes as extended sources. We thus carry out a separate search for diffuse galaxies in a stack of five-band images. We use the stacked images because they are deeper than any single-band image. 

\subsubsection{Stacked Images} 

We construct one stacked image per skycell from the sky-subtracted coadds $I_{b}$ of the five bands, which share the same pixel grid. The weights maximize the signal-to-noise ratio of a source with a given spectral energy distribution (SED):
\begin{equation}
I_{\rm stack} = \frac{\sum_b w_b\,I_b}{\sum_b w_b\,s_b}, \quad w_b = \frac{s_b}{\sigma_b^2},
\label{eq:stack}
\end{equation}
where $s_b$ is the flux density in band $b$ relative to F062 for the adopted SED, and $\sigma_b$ is the sky noise. We measure $\sigma_b$ in each skycell from the scatter of source-free sky after smoothing the image with a Gaussian of $2\arcsec$ FWHM and subtracting a version smoothed on a larger scale ($\sigma\simeq9\arcsec$). The weights thus reflect the noise on the scale of diffuse galaxies, including the correlated noise introduced by resampling, rather than the noise of individual pixels.

To define the weights, we adopt an empirical SED for a typical low-surface-brightness galaxy. We visually identify seven diffuse galaxies near the cluster center and take the median of their surface-brightness ratios relative to F062, which gives $s_b = 1$, 1.70, 1.74, 1.80, and 1.49 for F062, F106, F146, F158, and F213, respectively. With the normalization in Equation~(\ref{eq:stack}), a galaxy with this SED has the same surface brightness in the stack as in F062.

For the stacked images, we combine the empirical PSFs (Section~\ref{sec:PSF}) with the same weights, $P_{\rm stack} = \sum_b w_b s_b P_b / \sum_b w_b s_b$, and use the result in the fits. The median FWHM is $0\farcs155$, compared with $0\farcs148$ for the same measurement in F062. The combined PSF is exact only for the adopted SED. We propagate the rescaled pipeline weights into a variance image of the stack, and exclude pixels in which the weight of any band is below 20\% of its median.

\subsubsection{Detection of Diffuse Galaxies}

We detect the diffuse galaxy candidates from the stacked images. We first mask bright and compact sources in the SE++ catalog, because their halos and blends would dominate the detections. We mask all sources with a mean surface brightness within the half-light radius of $\langle\mu\rangle_e({\rm F062})<23.95$~mag~arcsec$^{-2}$, using ellipses of 1.5 times the Kron aperture that are enlarged for the brightest sources, and all sources with half-light radii smaller than $0\farcs3$. The masks cover a median of 10\% of a skycell. We then bin the stack to $0\farcs22$ per pixel and subtract the large-scale background, which we measure as the median in cells of $5\farcs5$ and smooth with a $5\times5$ cell ($27\arcsec$) median filter.

We smooth the image with Gaussians of $1\arcsec$, $2\arcsec$, and $4\arcsec$ FWHM and select local maxima above $4\sigma$ on each scale, where $\sigma$ is the scatter in source-free regions. The 117 skycells contain 339,666 such peaks, including repeated detections on different scales and in the overlap regions. We fit a S\'ersic profile to each peak in the binned image, without a PSF, and use the results only for a loose preselection and as initial values. We keep objects with $\langle\mu\rangle_e>23.3$~mag~arcsec$^{-2}$, $r_e>0\farcs42$, and an axis ratio $q>0.16$ that satisfy one of two conditions: (1) $\mu_0>22.7$~mag~arcsec$^{-2}$ and $r_e>0\farcs9$, or (2) an offset of more than $1.6\sigma$ from one of the mean scaling relations of Section \ref{sec:udg}. These limits are looser than those of the final selection. This step yields 75,576 objects.

\subsubsection{S\'ersic Fits} \label{sec:galfit}

We fit the stacked images with GALFIT version 3.0.5 \citep{Peng2002, Peng2010}. The model consists of a single S\'ersic profile \citep{Sersic1963} convolved with the PSF of the stack and a sky plane with free gradients. The free parameters of the source are its position, total magnitude, effective radius $r_e$ along the semimajor axis, S\'ersic index $n$ (0.2--8), $q$, and position angle. The cutouts have a half-width of six times the initial $r_e$, limited to $4\arcsec$--$25\arcsec$. The noise images include the Poisson noise of the source.

To limit the computing time, we first run a single quick fit for each object. We exclude 5386 objects without a fit because a bright star or a bright compact source dominates their light, and 28,446 objects based on the quick fit. The latter are too bright or too small to satisfy the final criteria ($\langle\mu\rangle_e<23.3$~mag~arcsec$^{-2}$, or both $r_e<1\arcsec$ and offsets below $2\sigma$ from all scaling relations), are more than 75\% masked, or are centered on a bright source. We perform the full fit for the remaining 41,744 objects. Among them, GALFIT converges for 37,969 objects. After removing repeated measurements of the same galaxy in the overlap regions and on different scales, 31,034 objects remain.

We next measure the total F062 magnitude $m$ of each galaxy with the shape from the stack. We convolve the best-fit S\'ersic model with the F062 PSF and fit it to the F062 image with the final mask. Only the normalization of the model and a sky plane are free, so this is a linear fit. All luminosities and surface brightnesses in this paper are based on this magnitude, while $r_e$, $n$, and $q$ are from the stack. This approach assumes that the light profile of a galaxy has the same shape in F062 as in the stack, i.e., that color gradients are negligible.

We then select objects with reliable GALFIT results. Many of the fitted objects are blended objects, halos of bright galaxies, or diffraction spikes. We thus consider a fit reliable when the source has a positive F062 flux, an $r_{e}$ smaller than the half-width of the cutout, and $q > 0.1$. We also require that at least 80\% of the area within $2r_e$ is covered by data, that the unmasked light in each quadrant is at least 50\% of that of the model, and that the light of other sources within $r_e$ is less than 0.6 times that of the model (up to 1.8 times for sources with a high local significance). The signal-to-noise ratio of the model in the stack must exceed 15, and its peak must exceed 4 times the scatter of the local background. Additionally, sources with large masks (i.e., with more than 60\% of the area within $r_{e}$ masked) are removed. As a result, we identify 8934 objects with reliable fits. 

\subsubsection{Surface Brightness and Size}

For sources with reliable fits, we compute the central surface brightness from the best-fit parameters (e.g., \citealp{Graham2005}):
\begin{equation}
\mu_0 = m + 2.5\log_{10}\left[2\pi q\, r_e^2 f(n)\right] - \frac{2.5\,b_n}{\ln 10}, 
\label{eq:mu0}
\end{equation}
where 
\begin{equation}
\quad f(n) = \frac{n\,e^{b_n}\,\Gamma(2n)}{b_n^{2n}},
\label{eq:fn}
\end{equation}
$m$ is the F062 magnitude, $r_e$ is in arcseconds, and $b_n$ is defined such that $r_e$ encloses half of the total light. This value describes the model before convolution with the PSF. We do not correct it for inclination, Galactic extinction, or cosmological surface brightness dimming.

To compare galaxies with scaling relations, we also derive the circularized effective radius $R_e = r_e\sqrt{q}$, the mean surface brightness within it, $\langle\Sigma\rangle_e = L/(2\pi R_e^2)$, and the surface brightness at $R_e$, $\Sigma_e = \langle\Sigma\rangle_e/f(n)$. The luminosity $L$ is the F062 luminosity, so $\langle\Sigma\rangle_e$ and $\Sigma_e$ are F062 surface brightnesses at the effective radius of the stack. We adopt a solar absolute magnitude of 4.65 and correct $L$ for a Galactic extinction of $A_{\rm F062}=0.044$~mag, based on $E(B-V)=0.017$. We note that the magnitudes are not corrected for Galactic extinction; we apply the correction only when deriving luminosities, although it is negligible.

\section{Identification of A3128 Ultra Diffuse Galaxies} \label{sec:udg}

We next identify the ultra-diffuse galaxies (UDGs) in the A3128 field. We use two widely used selection criteria. First, we identify UDGs based on the fixed limits in size and surface brightness following \citet{vanDokkum2015}. Second, we follow \citet{Lim2020} to identify UDGs with particularly low surface brightness and extended sizes compared to normal galaxies. We additionally conduct a visual inspection to remove contamination by normal galaxies or image artifacts. 

\begin{figure}
\centering
\includegraphics[width=0.45\textwidth]{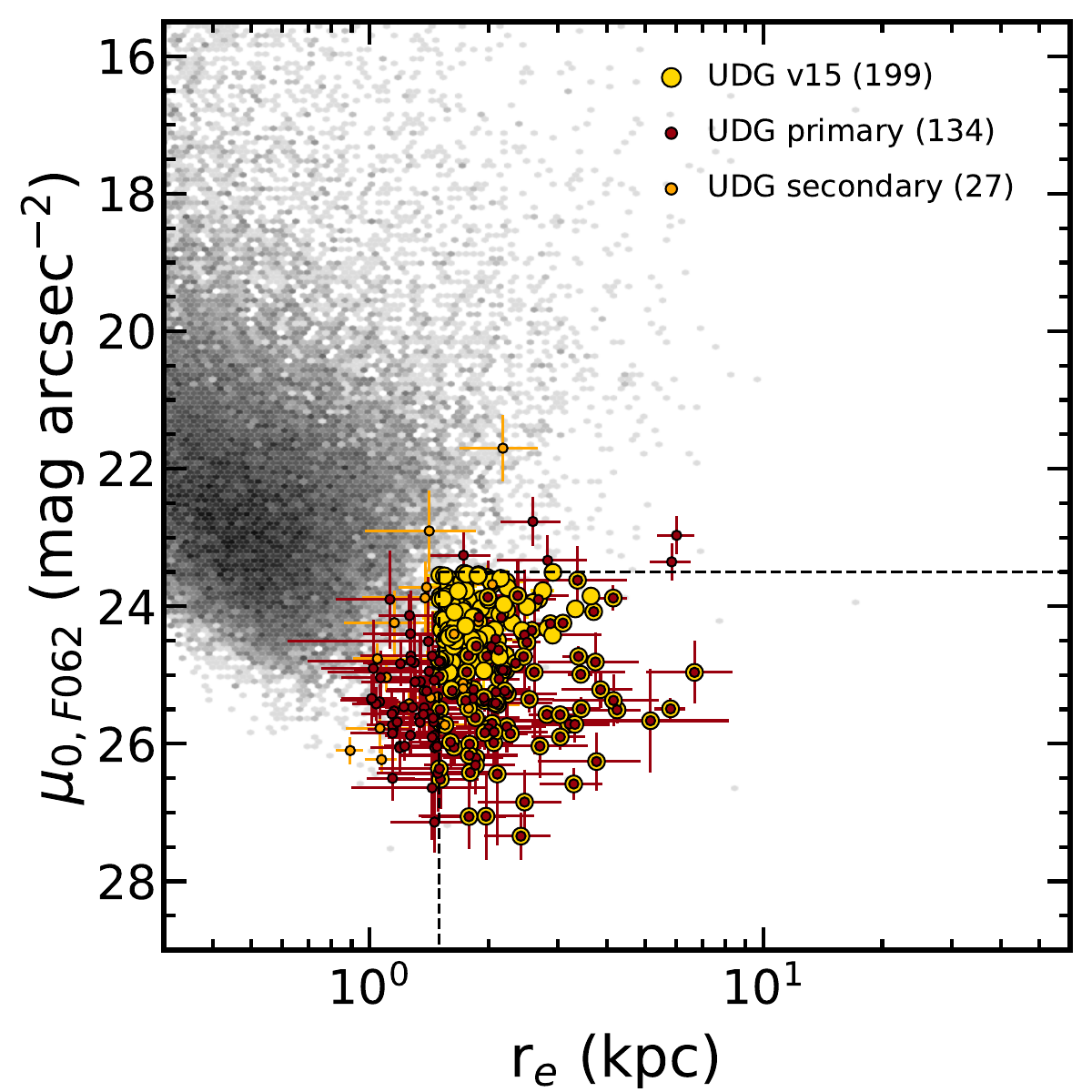}
\caption{Central surface brightness in F062 as a function of effective radius along the semimajor axis. Sizes assume that all galaxies are at the distance of A3128. Black dashed lines show the limits of \citet{vanDokkum2015}: $\mu_{0,{\rm F062}}>23.5$~mag~arcsec$^{-2}$ and $r_e>1.5$~kpc. Large yellow circles show the 199 visually confirmed UDGs that satisfy these limits. Small circles show the UDGs selected from the scaling relations of \citet{Lim2020}: 134 primary (red) and 27 secondary (orange). Small circles on top of large ones mark the 92 UDGs that satisfy both definitions. The background density map shows the other 40,190 galaxies with reliable S\'ersic fits in the F062 band. }
\label{fig:udg_v15}
\end{figure}

We first apply the UDG identification suggested by \citet{vanDokkum2015}. Figure \ref{fig:udg_v15} shows the central surface brightness versus the effective radius of galaxies in the A3128 field. The two dashed lines indicate the $\mu_0({\rm F062})>23.5$~mag~arcsec$^{-2}$ limit (slightly brighter than the original limit of \citealp{vanDokkum2015} because we used F062-band instead of $g-$band) and the $r_e>1.5$~kpc limit. \citet{vanDokkum2015} identified UDGs with effective radii larger than 1.5 kpc and surface brightnesses fainter than 23.5 mag arcsec$^{-2}$. Following these criteria, we identify 459 UDG candidates. 

We next identify UDG candidates following \citet{Lim2020}, who identify UDGs as outliers from the mean scaling relations of galaxies in the Virgo cluster. Similar to their approach, we define three scaling relations with respect to the F062-band luminosity $L$. The three quantities we use for these scaling relations are the surface brightness at the effective radius $\Sigma_e$, the mean surface brightness within the effective radius $\langle\Sigma\rangle_e$, and the circularized effective radius $R_e$. It should be noted that \citet{Lim2020} derived their scaling relations from galaxies in the $\sim4$ deg$^{2}$ core region of the Virgo Cluster, whereas the relations in this study are derived from galaxies across the entire observed field.

\begin{figure*}
\centering
\includegraphics[width=0.95\textwidth]{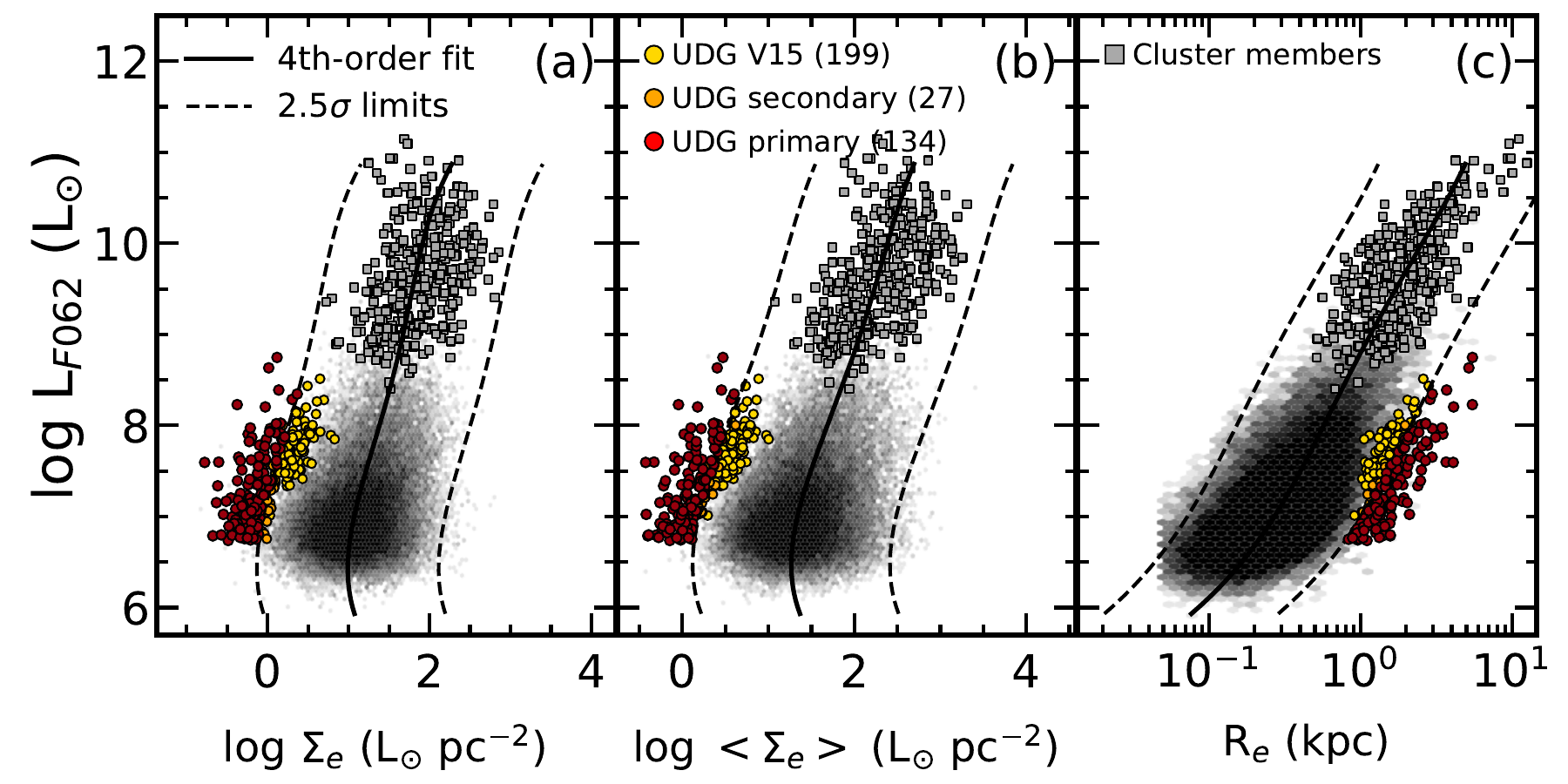}
\caption{The F062-band luminosity as a function of (a) the surface brightness, (b) the mean surface brightness, and (c) the effective radius of galaxies in the A3128 field (the background density maps). Black squares mark the cluster members. Solid lines indicate the best-fit fourth-order polynomials to the mean of each parameter as a function of the F062-band luminosity. Dashed lines show the $2.5\sigma$ boundaries. Galaxies with surface brightness and mean surface brightness lower than the $2.5\sigma$ lower limit and $R_{e}$ larger than the $2.5\sigma$ upper limit are identified as primary UDG candidates (red circles). Galaxies satisfying at least one of the selection criteria are classified as secondary UDG candidates (yellow circles). }
\label{fig:udg_selection}
\end{figure*}

Figure \ref{fig:udg_selection} displays the three scaling relations. We derive the mean relations from our own data, using the 42,403 reliable fits to F062 alone (S\'ersic fits to the F062 images of the galaxies in the SE++ catalog). We divide the galaxies into bins of 0.25~dex in $\log L$ and compute the mean $\log\Sigma_e$, $\log\langle\Sigma\rangle_e$, and $\log R_e$ in each bin with at least 10 galaxies. We then fit a fourth-order polynomial to the means of each quantity, weighted by their uncertainties:
\begin{equation}
\log Y = \sum_{i=0}^{4} a_i\,x^i, \quad x = \log(L/L_\odot) - 8,
\label{eq:scaling}
\end{equation}
where $Y$ is $\Sigma_e$, $\langle\Sigma\rangle_e$, or $R_e$. We define the scatter $\sigma$ of each relation as the standard deviation of the residuals of all galaxies, and assume that it does not depend on luminosity.

We apply these relations to the galaxies with reliable stacked fits and $m_{\rm F062}<25$. Following \citet{Lim2020}, we divide the outliers into two classes:
\begin{enumerate}
\item \textit{Primary candidates} lie more than $2.5\sigma$ below the mean relations in both $\Sigma_e$ and $\langle\Sigma\rangle_e$, and more than $2.5\sigma$ above the mean relation in $R_e$.
\item \textit{Secondary candidates} satisfy one or two of these three criteria.
\end{enumerate}
At a given luminosity, $\langle\Sigma\rangle_e$ is determined by $R_e$ alone, so these two criteria select nearly the same galaxies. The classification therefore rests on two independent conditions: a large $R_e$ and a low $\Sigma_e$. We then identify 586 UDG candidates, including 416 primary and 170 secondary.

In total, there are 833 candidates, and only 212 galaxies satisfy both definitions of \citet{vanDokkum2015} and \citet{Lim2020}. The two definitions differ because the scaling relations include faint galaxies that are large for their luminosity but smaller than 1.5~kpc, whereas the fixed limits include more luminous galaxies that are not outliers for their luminosity. We thus investigate all 833 UDG candidates. 

We next visually inspect all 833 candidates based on the color images. We simply classify the targets into four types. The first type is obvious UDGs, which are large galaxies with smooth and diffuse light. The second type is normal galaxies with a bright nucleus or clear structure such as spiral arms, probably in the background. The third type is fragments of other big galaxies. The last type is image artifacts, including noisy structures or image ghosts. Six co-authors (TwK, JIP, IJ, YJ, ThK, MGL) examine the entire image set, and two of the co-authors confirm the visual inspection. We classify 268 candidates (32\%) as UDGs, 398 (48\%) as normal galaxies, 68 (8\%) as fragments, and 99 (12\%) as artifacts. 

The final sample contains 268 UDGs. Of these, 92 objects satisfy both selections, 199 are selected based on the definition of \citet{vanDokkum2015}, and 161 (134 primary and 27 secondary) are selected based on the definition of \citet{Lim2020}. Figure~\ref{fig:thumbnails} shows color images of selected UDGs, and we show the images of all UDGs in the Appendix. Table \ref{tab:catalog} lists all 268 UDGs. 

\begin{figure*}
\centering
\includegraphics[width=0.98\textwidth]{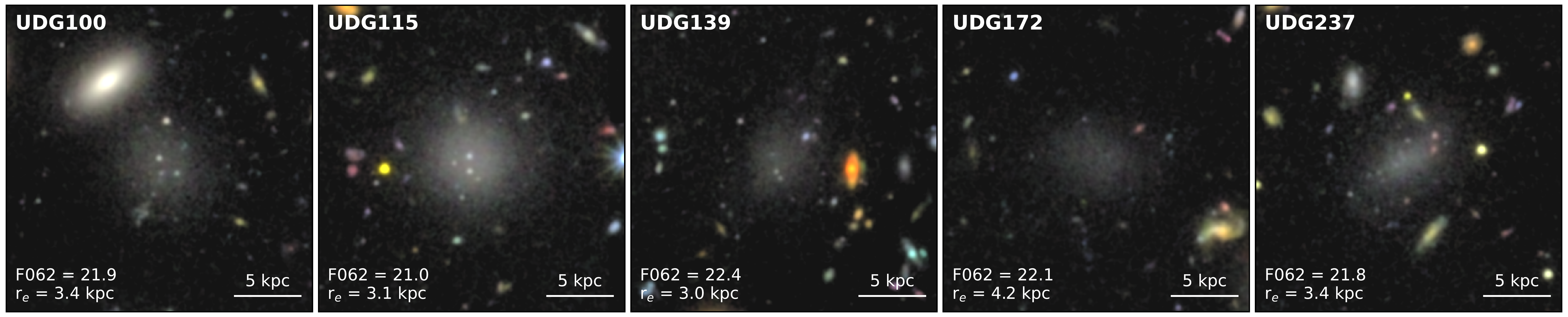} 
\caption{The color images of five example UDG candidates in the A3128 field. We show the color images of all UDG candidates in the Appendix. }
\label{fig:thumbnails}
\end{figure*}

\begin{deluxetable*}{lccccccc}
\tablecaption{Catalog of the UDGs in the Field of A3128 \label{tab:catalog}}
\tablehead{
\colhead{ID} & \colhead{R.A.} & \colhead{Decl.} & \colhead{F062} &
\colhead{$r_e$} & \colhead{$n$} & \colhead{$\log(L_{\rm F062}/L_\odot)$} &
\colhead{$\log(M_{*}/~\Msun)$} \\
\colhead{} & \colhead{(deg)} & \colhead{(deg)} & \colhead{(mag)} &
\colhead{(kpc)} & \colhead{} & \colhead{} & \colhead{} }
\startdata
UDG001 & 52.72334 & $-52.92733$ & $21.27\pm0.13$ & $6.67\pm1.64$ & $1.32\pm0.26$ & $8.23\pm0.05$ & $8.02\pm0.20$ \\
UDG002 & 52.33591 & $-52.47287$ & $20.26\pm0.07$ & $6.01\pm0.65$ & $1.79\pm0.18$ & $8.63\pm0.03$ & $8.75\pm0.18$ \\
UDG003 & 52.93406 & $-52.73891$ & $19.97\pm0.06$ & $5.84\pm0.70$ & $1.49\pm0.17$ & $8.75\pm0.03$ & $8.62\pm0.23$ \\
UDG004 & 52.55737 & $-52.61530$ & $21.33\pm0.17$ & $5.80\pm0.53$ & $0.67\pm0.08$ & $8.20\pm0.07$ & $8.21\pm0.24$ \\
UDG005 & 52.79371 & $-52.72860$ & $22.86\pm0.25$ & $5.16\pm3.00$ & $1.45\pm0.60$ & $7.59\pm0.10$ & $7.43\pm0.27$ \\
UDG006 & 52.74638 & $-52.58822$ & $22.08\pm0.13$ & $4.25\pm0.62$ & $0.91\pm0.14$ & $7.90\pm0.05$ & $7.69\pm0.26$ \\
UDG007 & 52.90916 & $-52.53331$ & $22.81\pm0.18$ & $4.16\pm1.25$ & $1.08\pm0.29$ & $7.61\pm0.07$ & $7.35\pm0.28$ \\
UDG008 & 52.66985 & $-52.49904$ & $20.87\pm0.08$ & $4.15\pm0.35$ & $1.22\pm0.11$ & $8.39\pm0.03$ & $8.34\pm0.21$ \\
UDG009 & 52.80888 & $-52.80530$ & $22.17\pm0.17$ & $3.85\pm0.79$ & $0.99\pm0.19$ & $7.87\pm0.07$ & $7.78\pm0.25$ \\
UDG010 & 52.34029 & $-52.80480$ & $22.85\pm0.30$ & $3.76\pm1.10$ & $0.98\pm0.39$ & $7.60\pm0.12$ & $7.66\pm0.23$
\enddata
\tablecomments{Coordinates (J2000) are the centers of the best-fit S\'ersic models. F062 is the total model magnitude (AB), not corrected for Galactic extinction. The effective radius $r_{e}$ is measured along the semimajor axis. The luminosity is corrected for Galactic extinction and assumes a solar absolute magnitude of $M_{\rm F062}=4.65$. The stellar masses are from CIGALE. Sizes, luminosities, and stellar masses assume that all galaxies are at the distance of A3128 ($z=0.0599$); the uncertainties do not include the uncertainty in the distance. The uncertainties in $\log L_{\rm F062}$ include only the uncertainties in the magnitudes. (This table is available in its entirety in machine-readable form.)}
\end{deluxetable*}

\section{Properties of A3128 Ultra Diffuse Galaxies} \label{sec:prop}

We examine the structural properties, stellar masses, and spatial distribution of the 268 UDGs, assuming that all UDGs are at the distanace of A3128. For comparison, we use the spectroscopic members of A3128 (see Section \ref{sec:data}). Among 391 spectroscopically identified members, 355 members have reliable fits to the F062 images. We thus compare UDG properties with these 355 members. 

\subsection{Structural Properties and Stellar Masses} \label{sec:struct_prop}

\begin{figure}
\centering
\includegraphics[width=0.45\textwidth]{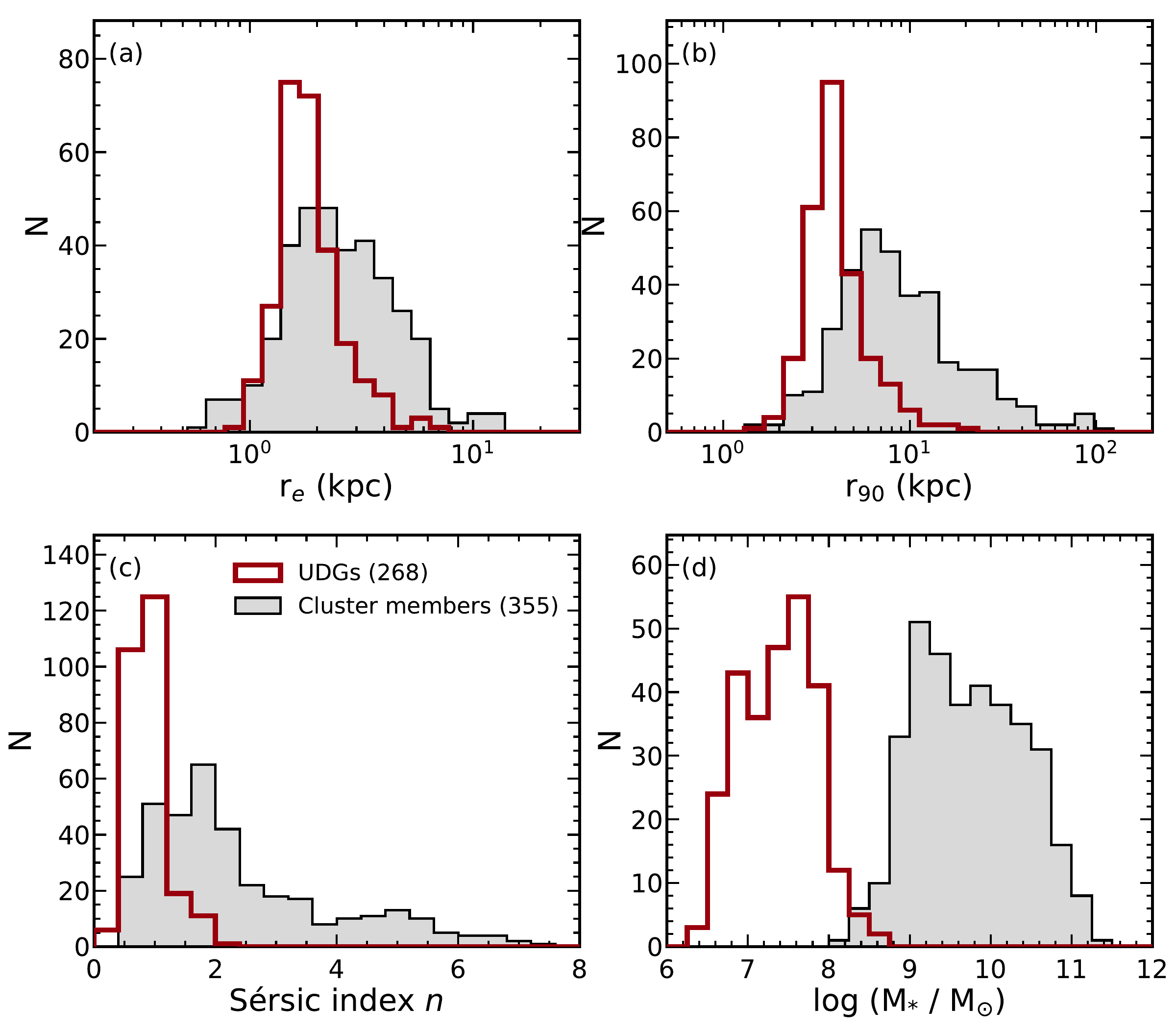} 
\caption{The distributions of physical properties of UDGs: (a) the effective radius, (b) $R_{90}$, (c) the S\'ersic index, and (d) the stellar mass. Red open histograms show the 268 UDGs. For comparison, we also show the distributions of the 355 spectroscopically identified members of A3128 with reliable fits (gray filled histograms). Both radii are along the semimajor axis. }
\label{fig:selection}
\end{figure}

Figure \ref{fig:selection} compares the distributions of the effective radius $r_e$, the radius that contains 90\% of the light ($R_{90}$), the S\'ersic index $n$, and the stellar mass of the UDGs with those of the 355 members. Both radii are measured along the semimajor axis. We compute $R_{90}$ from the best-fit $r_e$ and $n$, so it is not an independent measurement. The structural parameters of the UDGs are from the fits to the stacked images, and those of the members are from the fits to F062 alone. Table~\ref{tab:properties} lists the medians and the 16th--84th percentile ranges.

\begin{deluxetable}{lcc}
\tablecaption{Properties of the UDGs and the Cluster Members} \label{tab:properties}
\tablehead{
\colhead{Property} & \colhead{UDGs} & \colhead{Members}
}
\startdata
Number & 268 & 355 \\
$r_e$ (kpc) & 1.76 (1.39--2.44) & 2.41 (1.47--4.47) \\
$R_{90}$ (kpc) & 3.85 (2.92--5.51) & 7.85 (4.41--18.90) \\
$n$ & 0.86 (0.63--1.12) & 1.91 (1.04--4.11) \\
$\log(M_{*}/~\Msun)$ & 7.42 (6.86--7.82) & 9.71 (9.04--10.49)
\enddata
\tablecomments{Medians, with the 16th--84th percentile ranges in parentheses. Radii are along the semimajor axis.}
\end{deluxetable}

The UDGs have a median effective radius of 1.76~kpc. Of the 268 UDGs, 205 (76\%) are larger than 1.5~kpc and 24 (9\%) are larger than 3~kpc; the largest has $r_e=6.7$~kpc. The lower end of the distribution reflects our selection. All UDGs that satisfy the definition of \citet{vanDokkum2015} are larger than 1.5~kpc by construction, whereas the 69 UDGs selected only from the scaling relations of \citet{Lim2020} have a median $r_e$ of 1.30~kpc.

The light profiles of the UDGs are close to exponential or shallower in the center. The median S\'ersic index is 0.86, and 255 UDGs (95\%) have $n<1.5$, which is broadly consistent with previous studies of UDGs (e.g., \citealp{Koda2015,Roman2017, Bautista2023}). In contrast, the members have a broad distribution with a median of 1.91, and only 32\% have $n<1.5$. Because of the low $n$, the light of the UDGs has little extended emission at large radii: the median $R_{90}/r_e$ is 2.2 for the UDGs and 3.2 for the members. The two samples therefore differ more in $R_{90}$ than in $r_e$.

We also estimate stellar masses based on spectral energy distribution (SED) fitting with CIGALE (Code Investigating GALaxy Emission, \citealp{Boquien2019}). We use the Roman five-band photometry of the UDGs and cluster members, assuming that all of them are at the cluster redshift (i.e., $z=0.0599$).

We adapt the CIGALE parameter settings from previous SED fitting of UDGs \citep{Buzzo2024} and cluster members \citep{Sohn2017, Park2026}. We use the \citet{Bruzual2003} stellar population synthesis (SPS) models with a \citet{Chabrier2003} initial mass function and four metallicities ($Z = 0.0004$, 0.004, 0.008, and 0.02). We assume a delayed-$\tau$ star formation history without a burst, with $e$-folding times of 0.1--10~Gyr and stellar population ages of 0.5--12~Gyr. For dust attenuation, we adopt the \citet{Calzetti2000} law with $E(B-V)$ from 0.0 to 1.07. To account for systematic uncertainties, we add 5\% of the flux in quadrature to the flux uncertainty in each band.

CIGALE simultaneously determines the stellar mass, metallicity, and stellar population age. We use the likelihood-weighted mean from the Bayesian analysis (\texttt{bayes.stellar.m\_star}) as the stellar mass estimate. The stellar mass uncertainty is the $1\sigma$ standard deviation of the likelihood-weighted distribution.

The stellar masses of the UDGs range from $\log(M_{*}/~\Msun)=6.4$ to 8.8 with a median of 7.42; the typical uncertainty is 0.24~dex. The median mass of the members is about 200 times larger. The two samples hardly overlap in stellar mass, because the least massive member has $\log(M_{*}/~\Msun)=8.2$. The differences in Figure~\ref{fig:selection} thus reflect the difference in stellar mass as well as the diffuse nature of the UDGs, and we cannot compare the two samples at fixed mass. However, the 50 members with $\log(M_{*}/M_{\odot})<9$ have a median $r_e$ of 1.82~kpc and a median $n$ of 1.36. The UDGs are as large as these low-mass members, although their typical stellar mass is lower by more than a factor of 10.

The two definitions select UDGs with different stellar masses. The median $\log(M_{*}/M_{\odot})$ is 7.55 for the UDGs that satisfy the definition of \citet{vanDokkum2015} and 7.11 for those that satisfy the definition of \citet{Lim2020}. The fixed size limit favors more massive galaxies, whereas the scaling relations also select smaller galaxies that are large for their luminosity. The S\'ersic indices of the two samples are similar, with medians of 0.84 and 0.86, respectively.

\subsection{Spatial Distribution} \label{sec:spatial}

\begin{figure*}
\centering
\includegraphics[width=0.95\textwidth]{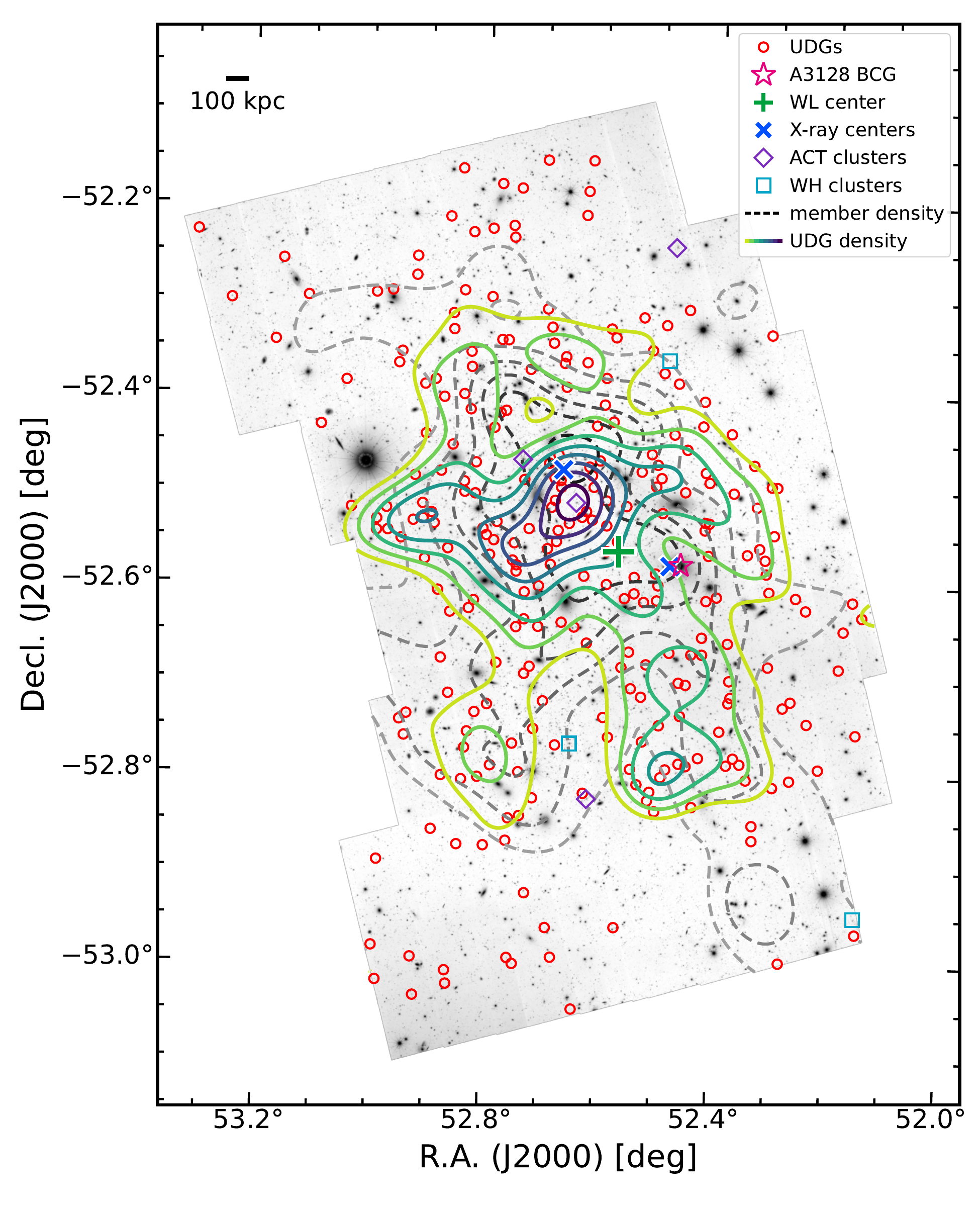} 
\caption{Spatial distribution of the 268 UDGs (red circles). Solid and dashed contours show the number densities of the UDGs and the cluster members, respectively; darker colors indicate higher densities. The contours start at 0.2~arcmin$^{-2}$ and increase in steps of 0.05~arcmin$^{-2}$ for the UDGs and 0.1~arcmin$^{-2}$ for the members. The star marks the adopted center of A3128, blue crosses mark the X-ray centers, and the green plus sign marks the weak-lensing center. Diamonds and squares mark clusters from the ACT and WH catalogs, respectively.}
\label{fig:density}
\end{figure*}

Figure \ref{fig:density} shows the spatial distribution of the UDGs (red circles). We also show the number density maps of the UDGs (solid lines) and the cluster members (dashed lines), smoothed with a Gaussian of $\sigma = 2\arcmin$ (0.14~Mpc). For both sets of contours, darker colors indicate higher number density. For comparison, we mark the BCG of A3128 (magenta star), the two X-ray centers (blue crosses; \citealp{Werner2007}), the weak-lensing center (green plus; \citealp{McCleary2015}), and known background clusters: ACT-CL~J0330.9$-$5228, ACT-CL~J0330.3$-$5249, and ACT-CL~J0329.8$-$5215 \citep{Menanteau2010, Hilton2021, ACT2026}, and WH~J033035.8$-$524609, WH~J032956.8$-$522151, and WH~J032834.1$-$525816 \citep{Wen2024}.

The number density of UDGs is not uniform over the field. It peaks at 0.57~arcmin$^{-2}$, compared with a mean of 0.15~arcmin$^{-2}$ over the field. The highest peak of the UDG map lies northeast of the BCG, at a projected distance of $7\farcm9$ (0.55~Mpc). The number density of the cluster members also peaks away from the BCG, in a similar direction, at $9\farcm6$ (0.67~Mpc). The two peaks are separated by $2\farcm8$, comparable to the smoothing scale. The UDG peak lies closer to the weak-lensing center than the member peak does. It also lies within $0\farcm2$ of ACT-CL~J0330.9$-$5228 ($z = 0.44$), suggesting that background galaxies contribute to the peak.

Figure \ref{fig:radial} shows the surface number density profiles of the UDGs and of all 391 members as a function of projected distance from the cluster center. Because A3128 has a complex structure, we use two centers. Figures \ref{fig:radial} (a) and (b) show the profiles with respect to the BCG and to the weak-lensing center \citep{McCleary2015}, respectively; the latter lies $4\farcm0$ (0.28 Mpc) from the BCG. Around the BCG, the UDG density decreases from $70 \pm 19$ Mpc$^{-2}$ within 0.25~Mpc to $15 \pm 4$ Mpc$^{-2}$ at 1.9 Mpc. Around the weak-lensing center, it decreases from $84 \pm 21$ to $10 \pm 3$ Mpc$^{-2}$ over the same range. Despite this small difference, both profiles decrease toward the cluster outskirts.

We fit an exponential profile, $\Sigma \propto \exp(-R/R_s)$, to the individual positions within the observed area. With the BCG as the center, the scale lengths are $R_s = 1.04 \pm 0.13$ Mpc for the UDGs and $1.00 \pm 0.10$ Mpc for the members. The profiles around the weak-lensing center are also well described by the exponential model, with $R_{s} = 0.82 \pm 0.09$ Mpc for the UDGs and $0.80 \pm 0.07$ Mpc for the members.

The UDGs and the members have similar radial distributions for either center. The median projected distances of the UDGs and the members are 0.93 and 0.94~Mpc from the BCG, and 0.86 and 0.83~Mpc from the weak-lensing center. Kolmogorov--Smirnov tests show no evidence for a difference between the two samples ($p = 0.94$ and 0.80, respectively). The number ratio of UDGs to members is also independent of radius: $0.70 \pm 0.13$ within 0.5~Mpc and $0.69 \pm 0.10$ at 1--1.5~Mpc from the BCG, compared with $0.69 \pm 0.12$ and $0.68 \pm 0.11$ from the weak-lensing center. We note, however, that this comparison does not account for the incompleteness of the spectroscopic sample, which may depend on radius.

The concentration of UDGs toward the cluster center also provides a statistical test of membership. Within $15\arcmin$ (1.04~Mpc) of the center, the UDG density is 0.238~arcmin$^{-2}$. In two regions at the ends of the field more than $20\arcmin$ from the center (hereafter, control regions), it is 0.073~arcmin$^{-2}$. If the control regions contain only background galaxies, $108 \pm 17$ of the 155 UDGs within $15\arcmin$ (69\%) belong to the cluster. The control regions probably also contain cluster galaxies, because the density of spectroscopic members decreases by a similar factor (3.4, compared with 3.3 for the UDGs). In that case, the number of cluster UDGs would be larger. The images of the control regions are shallower, but the completeness that we estimate from artificial galaxies is similar in the control regions and within $15\arcmin$, with a ratio of $0.94 \pm 0.10$.

The structural properties of the UDGs do not depend on the distance from the cluster center. We find no correlation between projected distance and $r_e$ or $n$ (Spearman coefficients of 0.01 for both). The stellar mass decreases slightly with distance, but the trend is weak (Spearman coefficient of $-0.13$, $p = 0.03$).

\begin{figure*}
\centering
\includegraphics[width=0.9\textwidth]{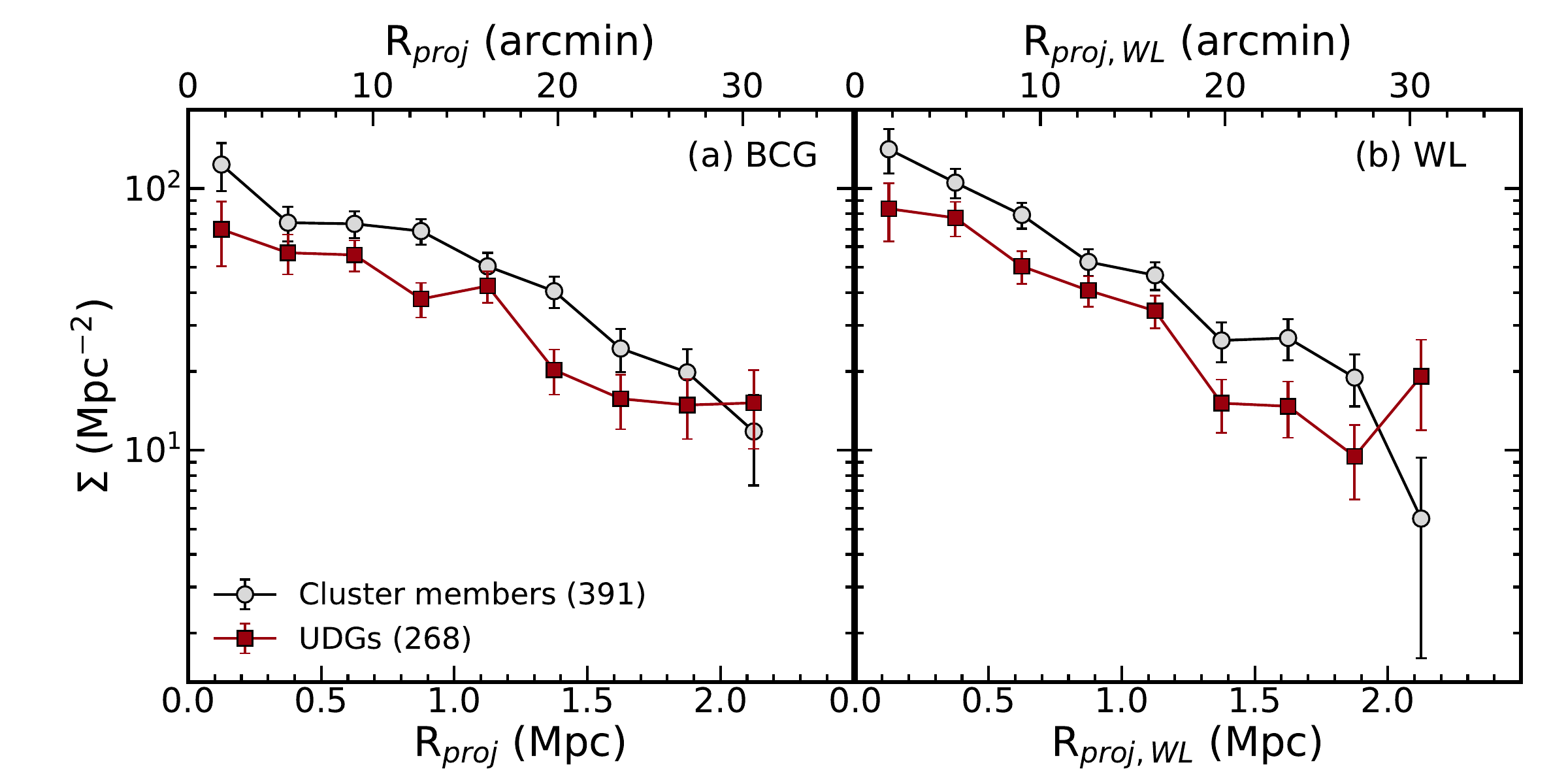}
\caption{Surface number density of the 268 UDGs (red squares) and the 391 spectroscopic members of A3128 (gray circles) as a function of the projected distance from (a) the BCG and (b) the weak-lensing center \citep{McCleary2015}. The densities are corrected for the fraction of each annulus covered by the images, but not for incompleteness or background. We omit annuli with less than 10\% coverage. Error bars show Poisson uncertainties.}
\label{fig:radial}
\end{figure*}

\section{Discussion} \label{sec:discussion}

\subsection{Comparison with UDGs in Other Clusters} \label{sec:comparison}

The spatial distribution of UDGs relative to normal galaxies varies among previous studies. In eight clusters at $0.044<z<0.063$, \citet{vanderBurg2016} find that UDGs follow the radial distribution of more massive quiescent galaxies, except within $\sim300$~kpc of the center, where the number density of UDGs is consistent with zero. A similar central deficit is seen at higher redshift: in the stacked radial number density profile of three Hubble Frontier Fields clusters at $0.308 \leq z \leq 0.375$, \citet{Lee2020} find that the profile of UDGs flattens toward the cluster center, while that of bright red-sequence galaxies continues to rise. In contrast, \citet{Lim2020} find that UDGs in Virgo are more centrally concentrated than other galaxies of similar luminosity. 

The A3128 UDGs follow the radial distribution of the spectroscopic members, whether we measure distances from the BCG or from the weak-lensing center (Figure~\ref{fig:radial}). Contamination by a uniform background would make the UDGs appear less concentrated than the cluster UDGs alone, so our data do not exclude that the cluster UDGs are more concentrated than the members. We also cannot determine whether UDGs are depleted in the core of A3128. Only six UDGs lie within $3\arcmin$ (0.2~Mpc) of the BCG and 11 within the same weak-lensing center, and the light of bright galaxies reduces our sensitivity in these regions.

\citet{vanderBurg2016} also show that the number of UDGs increases with cluster mass and reaches $\sim200$ in clusters with $M_{200}\simeq10^{15}~\Msun$. \citet{Lee2020} extend this relation to more massive clusters, estimating $644\pm104$ UDGs in Abell~370 ($M_{200}\simeq3\times10^{15}~\Msun$) and finding that the number of UDGs is nearly proportional to the host mass, $N({\rm UDG})\propto M_{200}^{0.99\pm0.05}$, for $M_{200}>10^{13}~\Msun$. For selection limits similar to those of \citet{vanDokkum2015}, we find 199 UDGs in the field (Section~\ref{sec:udg}). This number cannot be compared directly with these estimates, because it includes background galaxies and covers a region that is not defined by the virial radius.

A3128 is dynamically young. X-ray and weak-lensing observations show substructure in the cluster \citep{Werner2007, McCleary2015}, which lies in the Horologium-Reticulum supercluster \citep{Rose2002}. The irregular distribution of the candidates may partly reflect this state, but the contamination and the small number of cluster UDGs currently prevent a test of this connection.

\subsection{The Nature of the UDG Candidates} \label{sec:nature}

If they are at the distance of A3128, the UDG candidates have the luminosities of dwarf galaxies but are unusually extended for those luminosities. As summarized in Section~\ref{sec:intro}, the proposed origins of such galaxies fall into three groups: internal processes, such as formation in high-spin halos \citep{Amorisco2016} and expansion driven by repeated gas outflows \citep{DiCintio2017,Chan2018}; environmental transformation through ram-pressure stripping \citep{Tremmel2020} or tidal heating and stripping \citep{Carleton2019,Sales2020}; and early truncation of star formation in halos more massive than those of typical dwarf galaxies \citep{vanDokkum2016,Peng2016}. Structural parameters alone cannot discriminate among these scenarios. Halo masses derived from kinematics or globular cluster systems, together with stellar population constraints from the five-band photometry, would provide stronger tests.

The selection from scaling relations and the selection with fixed limits produce samples with limited overlap: 92 galaxies are common to samples of 161 and 199 (Section \ref{sec:udg}). The number of candidates also varies by a factor of 2.7 with the reference sample that defines the mean relations (586 with the fits to F062, and 219 if we derive the relations from similar fits to the stacked images). Conclusions about the abundance and properties of UDGs therefore depend strongly on the definition and its implementation, and samples from different studies should be compared only if they are selected in the same way.

The UDGs in A3128 have nearly exponential profiles (median $n=0.86$) and stellar masses typical of dwarf galaxies (median $\log(M_{*}/~\Msun)=7.4$), consistent with the diffuse end of the dwarf galaxy population. Their radial distribution is similar to that of the spectroscopic members, without additional concentration toward the cluster center. If tidal processes in the cluster core were the dominant formation channel, we would expect the UDGs to be more prevalent near the center \citep{Sales2020}. Our data provide no evidence for this trend, but the remaining contamination, the projected distances, and the unrelaxed state of A3128 limit this test.

\subsection{Limitations} \label{sec:limitations}

There are several limitations to studying the UDG population of A3128 based on our candidates only. First of all, our UDG identification is purely based on photometric information. Thus, the contamination by line-of-sight objects is unavoidable, although we carefully inspect all candidates visually. Without spectroscopy, we only provide the number density and physical properties of the A3128 UDG population based on the assumption of their membership. 

Much of the contamination probably consists of background galaxies. A normal galaxy at a higher redshift appears faint and has a low surface brightness because of cosmological dimming, and its size and luminosity are both underestimated when it is placed at the distance of A3128. The scaling relations do not remove such objects, because we derive them from all galaxies in the field, most of which are themselves in the background.

A luminous cluster at $z=0.44$ (ACT-CL J0330$-$5227) lies behind A3128, near the center of our field \citep{Werner2007, Hincks2010}. We find no evidence that it contributes a large fraction of the candidates: 25 UDGs lie within $5\arcmin$ of its position, compared with 18 expected from the density in the rest of the central $15\arcmin$. Such a small contribution is expected, because most members of the background cluster are too small in angular size to satisfy our selection. An effective radius of $1\farcs3$, which is 1.5~kpc at the distance of A3128, corresponds to 7.4~kpc at $z=0.44$, well above the sizes of dwarf galaxies. Large disk galaxies in the background cluster could still enter the sample, because cosmological surface brightness dimming is 1.6~mag at $z=0.44$, 1.3~mag more than at the redshift of A3128, and may bring them below our surface brightness limit. However, galaxies with $R_e\gtrsim7$~kpc are rare, and the small excess of candidates around the background cluster indicates that any such contamination is limited to a few objects.

A control field observed with the same filters and depth, and analyzed in the same way, would provide the most direct measurement of the contamination. Spectroscopy or deeper photometric redshifts are needed to establish the membership of individual candidates.

The UDG identification also has some limitations. First, we base the UDG identification on the scaling relations between structural parameters and the total luminosity derived from all galaxies in the field rather than from members of A3128. \citet{Lim2020} derived the scaling relations based on the spectroscopically identified members of the Virgo cluster. Dense spectroscopy of the cluster field (perhaps grism spectroscopy) would enable a refined determination of the scaling relations. 

We also assume the SED of the UDG population based on a few representative low surface brightness galaxies. We then construct the stacked images and the PSF for identifying the UDGs. For UDG candidates with vastly different colors, our method for making stacked images is not optimal. 

The UDG sample is also incomplete. We estimate the completeness of the automatic selection from artificial galaxies inserted into the images of 60 fields. We recover 692 (50\%) of the 1395 artificial galaxies that satisfy at least one of the two definitions. The completeness is 65\% for $23<\mu_0<25$~mag~arcsec$^{-2}$, 49\% for $25<\mu_0<26$, and 22\% for $26<\mu_0<27$. These values do not include losses in the visual inspection. The dependence of the selected fraction on exposure time also suggests that candidates are missed in the shallower images.

\section{Conclusion} \label{sec:conclusion} 

We present the first systematic search for UDGs in the field of the galaxy cluster A3128 ($z=0.0599$) based on the commissioning data from the Roman WFI. The images cover 1756~arcmin$^2$ in five bands (F062, F106, F146, F158, and F213). 

We first construct a multiband catalog for sources in the A3128 field. We also measure the structure of 8934 galaxies with S\'ersic fits to a stack of the five bands. Masking compact peaks in the residuals of the fit recovers the parameters of artificial nucleated and clumpy galaxies with median offsets below 0.1~mag in $\mu_0$ and 9\% in $r_e$. We then identify 833 UDG candidates with two definitions: 586 are outliers from the mean relations of surface brightness and size with luminosity, following \citet{Lim2020} (416 primary and 170 secondary candidates), and 459 satisfy the fixed limits of \citet{vanDokkum2015}. Only 212 candidates satisfy both. After visual inspection to remove normal galaxies and artifacts, we identify 268 UDGs in the A3128 field. 

If they are at the distance of A3128, the 268 UDGs have a median effective radius of 1.76~kpc and a median luminosity of $\sim10^{7.5}\,L_\odot$, typical of dwarf galaxies. Their median central surface brightness is $\mu_0=24.7$~mag~arcsec$^{-2}$ in F062. Their light profiles are nearly exponential, with a median S\'ersic index of 0.86, and 95\% of them have $n<1.5$. For comparison, the spectroscopic members of A3128 have a median effective radius of 2.41~kpc and a median S\'ersic index of 1.91, but are more luminous by a factor of $\sim100$.

We find $108\pm17$ more UDGs within $15\arcmin$ (1.0~Mpc) of the cluster center than expected from the outer parts of the field, or about 70\% of the 155 UDGs in this region. The excess remains $105\pm18$ after we correct for the lower completeness in the shallower outer parts. The UDGs follow the radial distribution of the spectroscopic members of A3128; the number density decreases by a factor of 3.3 between the central $15\arcmin$ and the outer parts of the field, compared with 3.4 for the members, and the median distances from the cluster center are $13\farcm3$ and $13\farcm5$ (0.93 and 0.94~Mpc), respectively. A Kolmogorov--Smirnov test finds no significant difference between the two distributions ($p=0.94$). Most of the UDGs in the central region are therefore probably members of A3128, although spectroscopy is required to confirm individual galaxies.

Our study demonstrates the capability of Roman to identify low surface brightness galaxies with luminosities of $\sim10^{7}\,L_\odot$ across the entire region of a nearby cluster. The main limitation is cluster membership rather than image quality. Redshift determination based on the analysis of the Roman grism data and dedicated spectroscopy would refine the UDG identification. Additionally, matched control fields with more extended observations would be an important next step toward a clean census of UDGs in A3128. 

\begin{acknowledgments}
J.S. is supported by the National Research Foundation of Korea (NRF) grant funded by the Korean government (MSIT) (RS-2026-25488355). This work was also supported by the Global-LAMP Program of the National Research Foundation of Korea (NRF) grant funded by the Ministry of Education (No. RS-2023-00301976). This work was also supported by Creative-Pioneering Researchers Program through Seoul National University. S.L. acknowledges the support from the National Research Foundation of Korea (NRF) grant funded by the Korea government (MSIT; grant Nos. RS-2025-23524824, RS-2026-25475101). I.J. acknowledges support from the Basic Science Research Program through the National Research Foundation of Korea (NRF) funded by the Ministry of Education (RS-2026-25565996).

The authors declare the use of generative AI in the research and writing process. According to the GAIDeT taxonomy (2026), the following tasks were delegated to GAI tools under full human supervision:
\begin{itemize}
\setlength{\itemsep}{0pt}
\setlength{\parskip}{0pt}
\item Literature search and systematization
\item Development of experimental or research protocols
\item Code generation
\item Data collection
\item Data analysis
\item Reformatting
\item Proofreading and editing
\end{itemize}
The GAI tool used was: Claude Opus 5.5. Responsibility for the final manuscript lies entirely with the authors. GAI tools are not listed as authors and do not bear responsibility for the final outcomes. Declaration submitted by: Jubee Sohn
\end{acknowledgments}

\facilities{Roman (WFI)}
\software{SourceXtractor++, GALFIT, photutils, CIGALE}

\bibliographystyle{aasjournalv7}
\bibliography{ms}{}

\appendix

\section{Color Images of the UDGs} \label{sec:appendix_images}

Figure 9 shows color images of all the UDGs we visually identified. We assign the F158, F106, and F062 images to the red, green, and blue channels, respectively. We subtract the local background from each band and scale the bands by the median colors of the UDGs, so that a galaxy with typical UDG colors appears neutral gray, and redder and bluer objects appear red and blue. We smooth the images slightly to enhance the diffuse light and display them with an arcsinh stretch, using the same intensity scale for all galaxies. Each image is centered on the best-fit S\'ersic model, with north up and east to the left. The field of view is $14\arcsec\times14\arcsec$ ($16.2\times16.2$~kpc) in Figure~\ref{fig:appendix_images}.

\begin{figure*}[ht]
\addtocounter{figure}{-1}
\centering
\label{fig:appendix_images}
\includegraphics[width=0.93\textwidth]{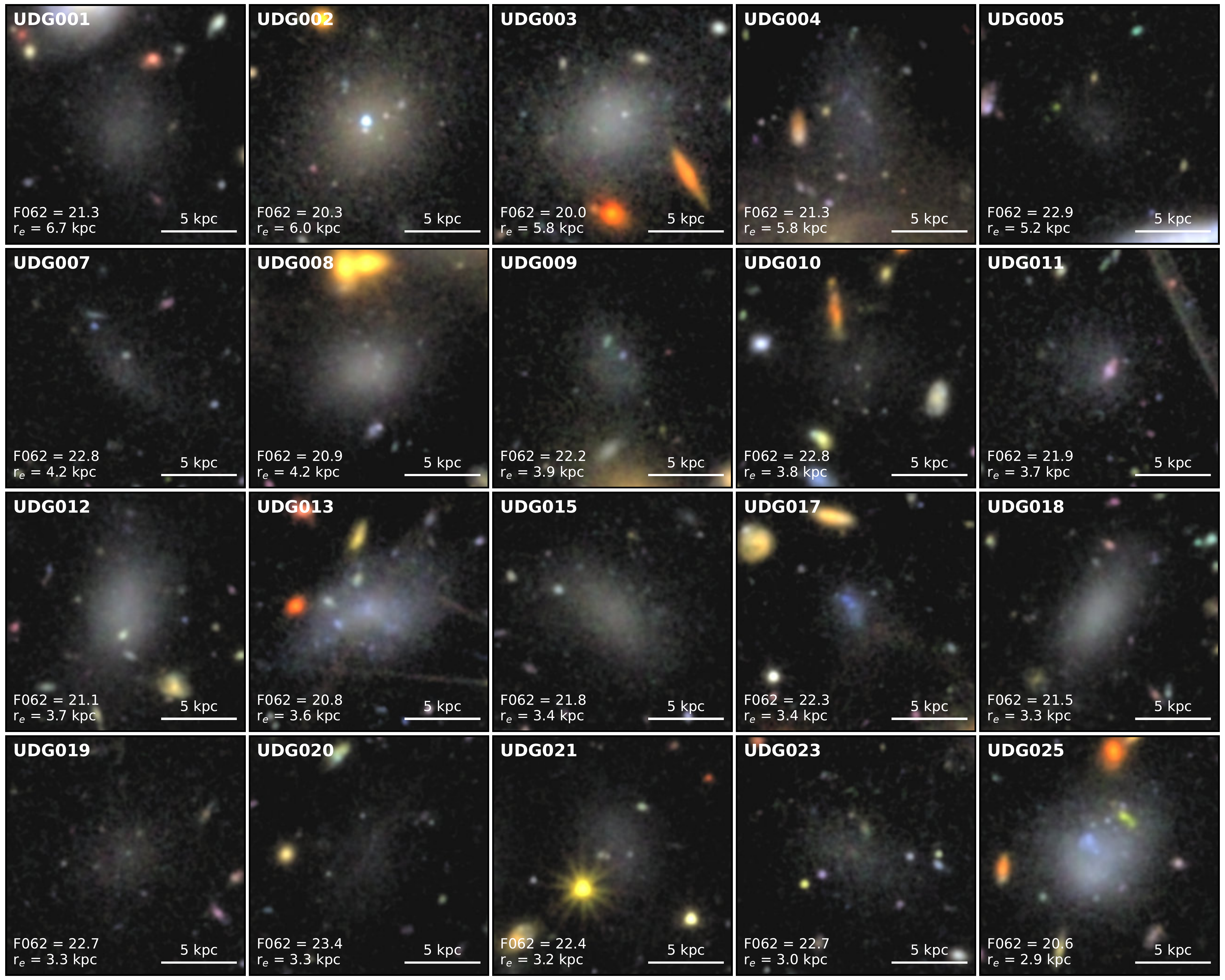}
\caption{Color images of the UDGs in the A3128 field, except for the five UDGs in Figure~\ref{fig:thumbnails}. The colors, intensity scale, orientation, and labels are the same as in Figure~\ref{fig:thumbnails}, but each panel is $14\arcsec\times14\arcsec$ ($16.2\times16.2$~kpc at the distance of A3128). The scale bars show 5~kpc.}
\end{figure*}

\begin{figure*}
\addtocounter{figure}{-1}
\centering
\includegraphics[width=0.93\textwidth]{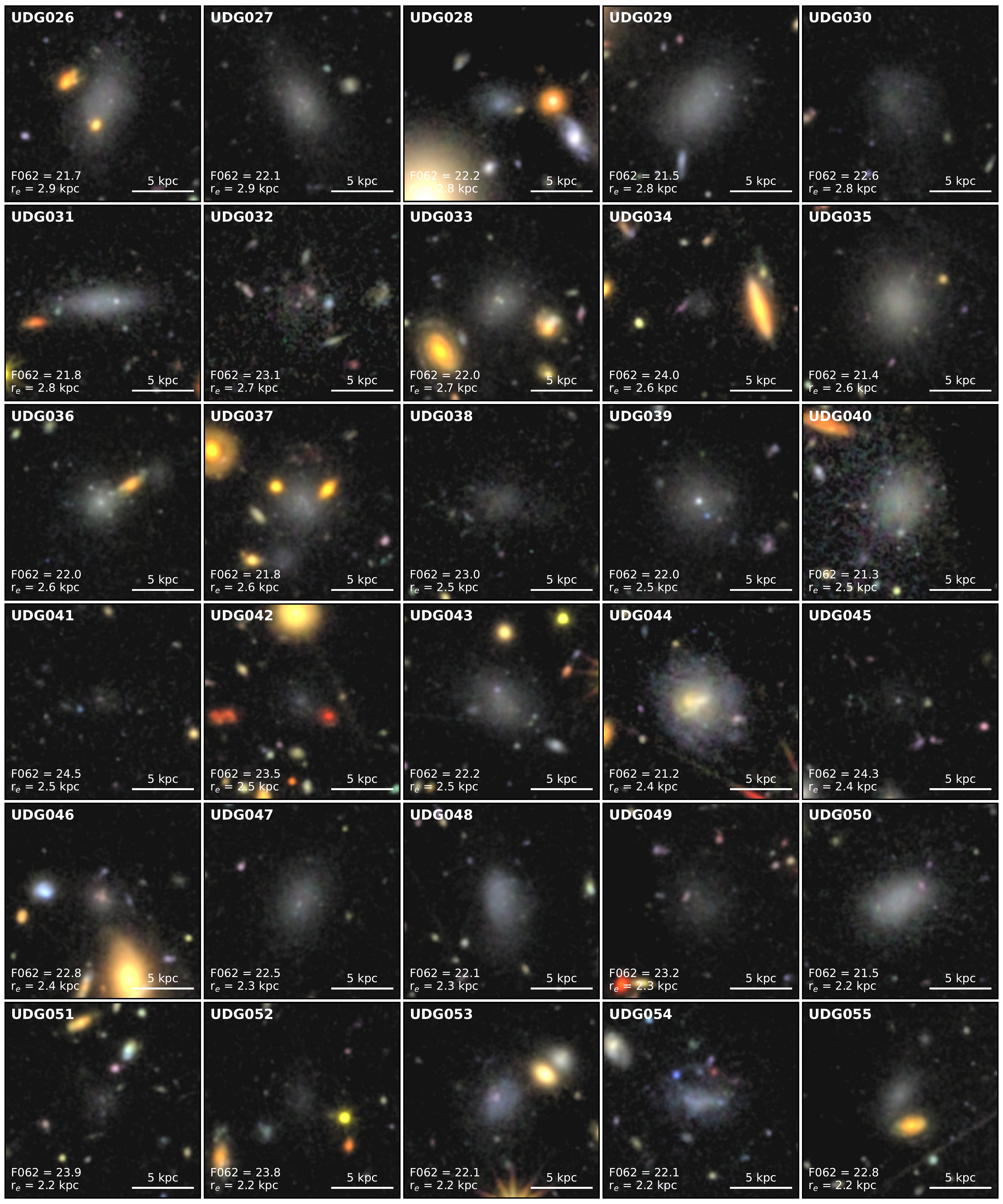}
\caption{(Continued).}
\end{figure*}

\begin{figure*}
\addtocounter{figure}{-1}
\centering
\includegraphics[width=0.93\textwidth]{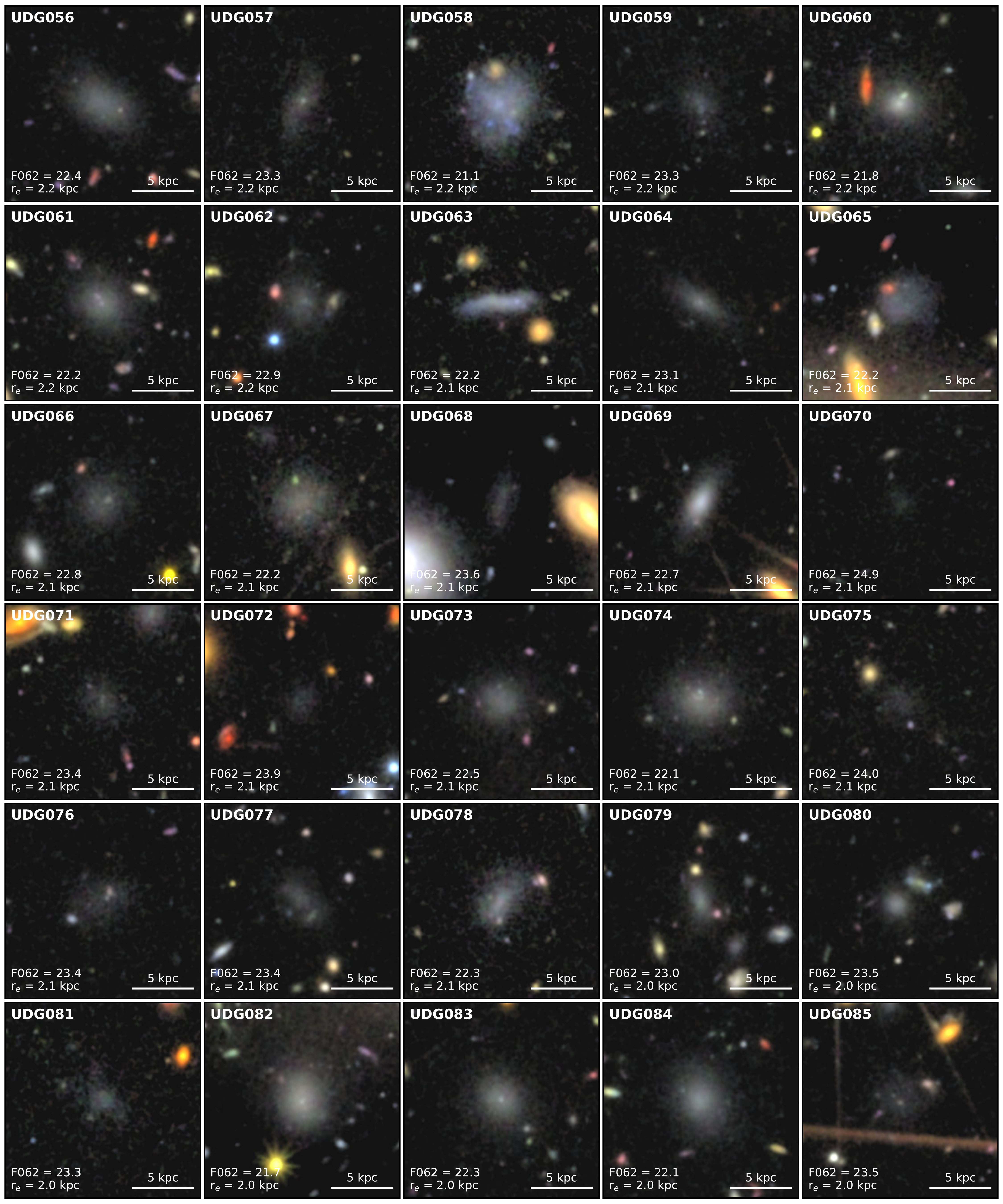}
\caption{(Continued)}
\end{figure*}

\begin{figure*}
\addtocounter{figure}{-1}
\centering
\includegraphics[width=0.93\textwidth]{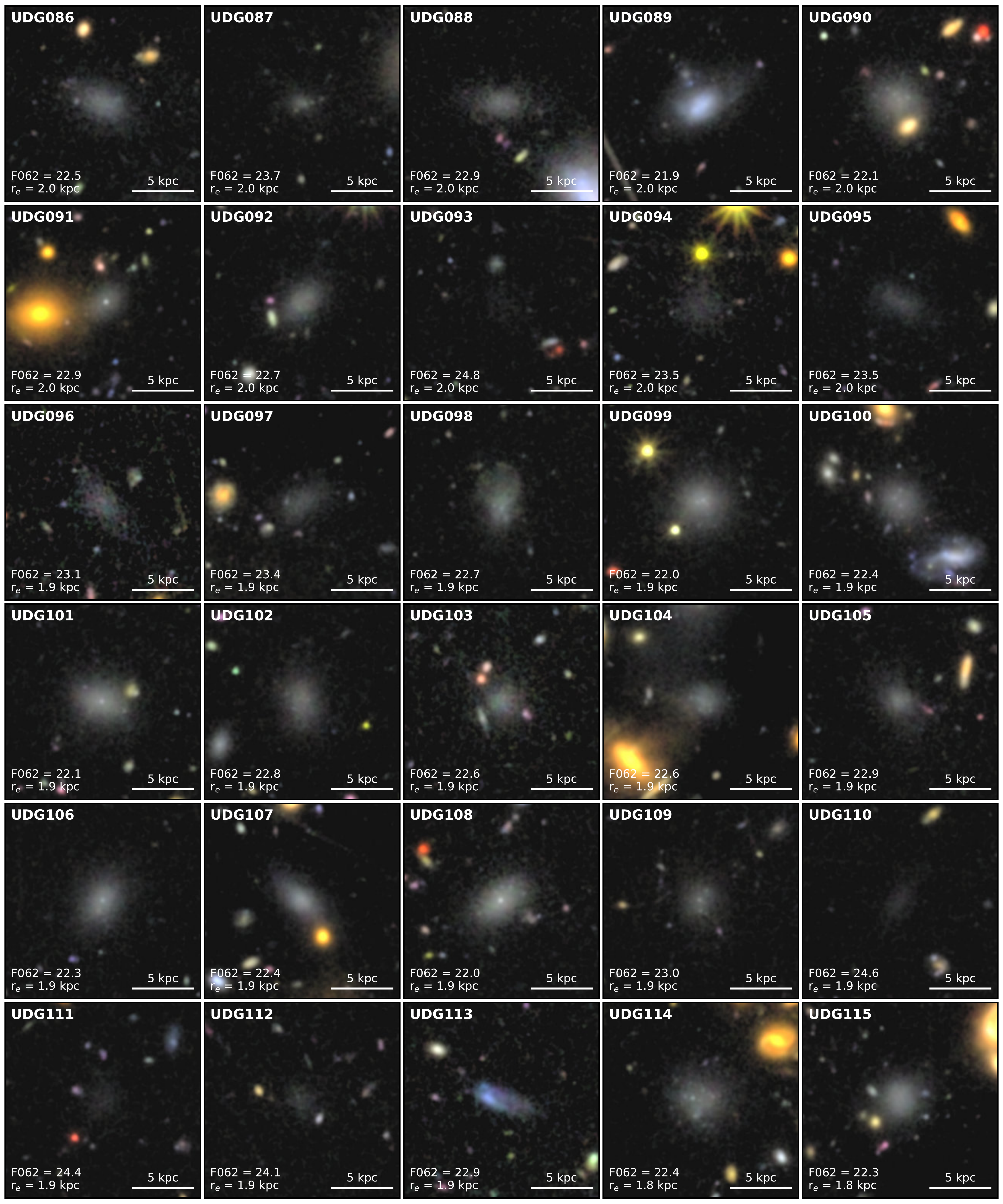}
\caption{(Continued)}
\end{figure*}

\begin{figure*}
\addtocounter{figure}{-1}
\centering
\includegraphics[width=0.93\textwidth]{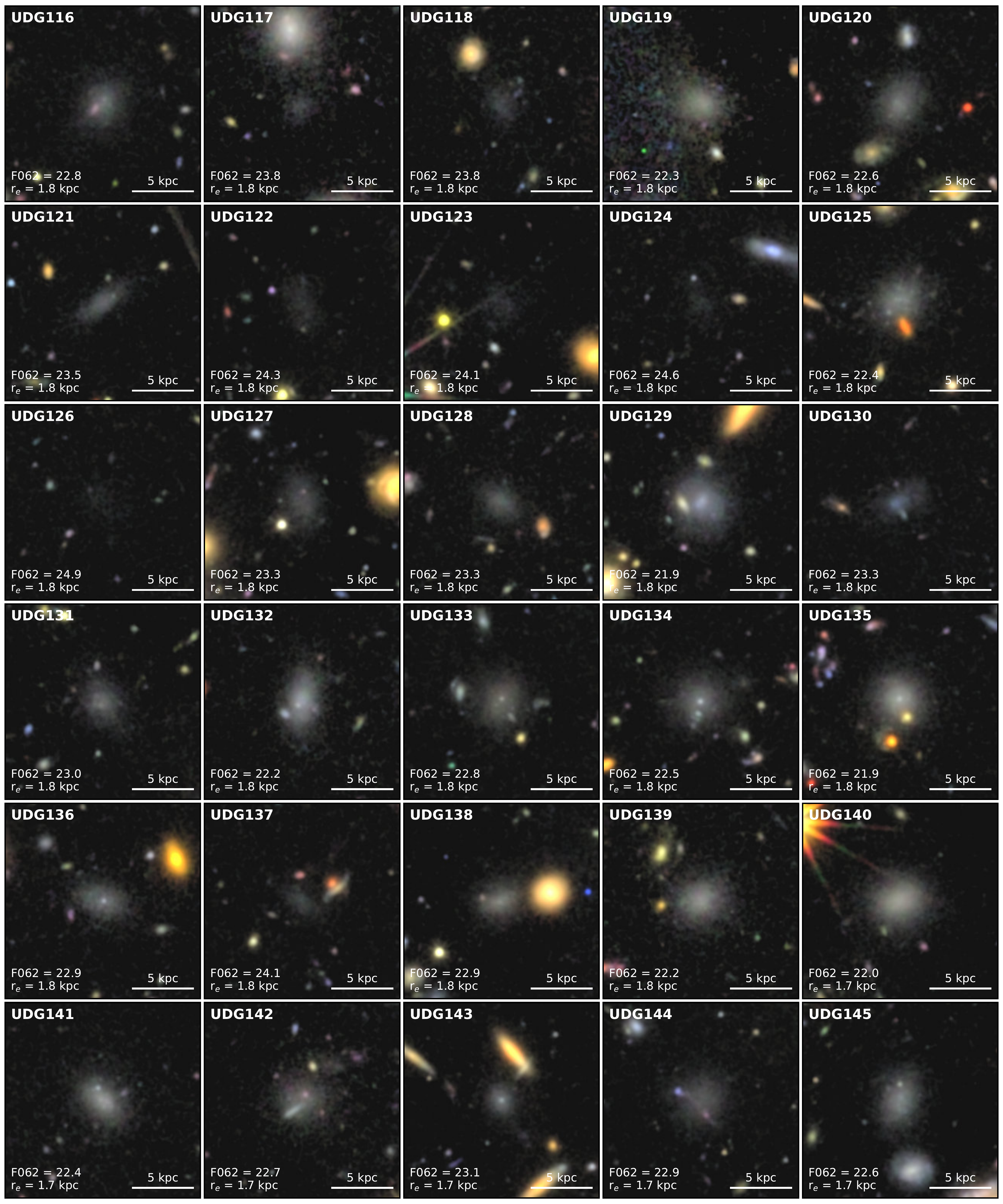}
\caption{(Continued)}
\end{figure*}

\begin{figure*}
\addtocounter{figure}{-1}
\centering
\includegraphics[width=0.93\textwidth]{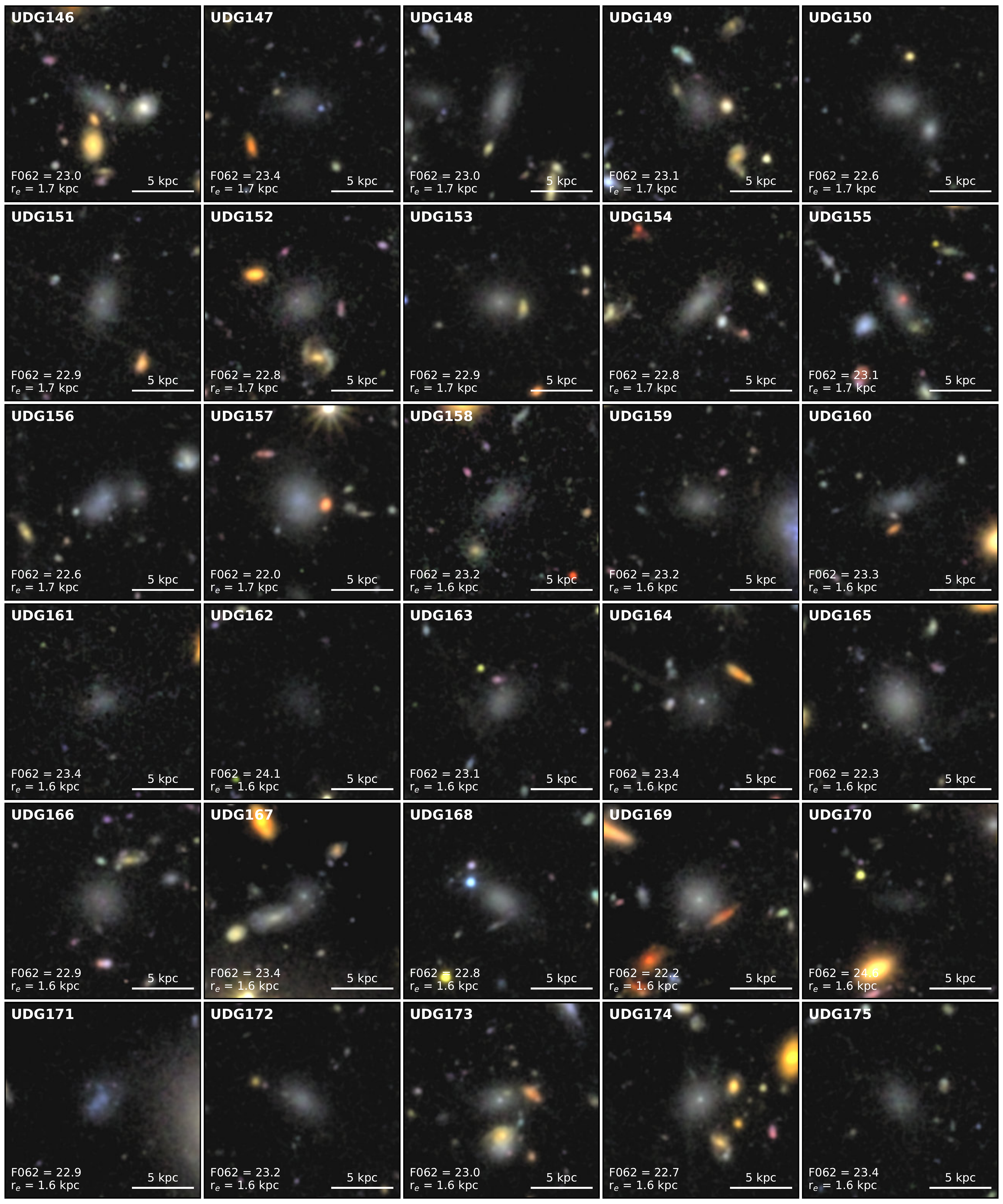}
\caption{(Continued)}
\end{figure*}

\begin{figure*}
\addtocounter{figure}{-1}
\centering
\includegraphics[width=0.93\textwidth]{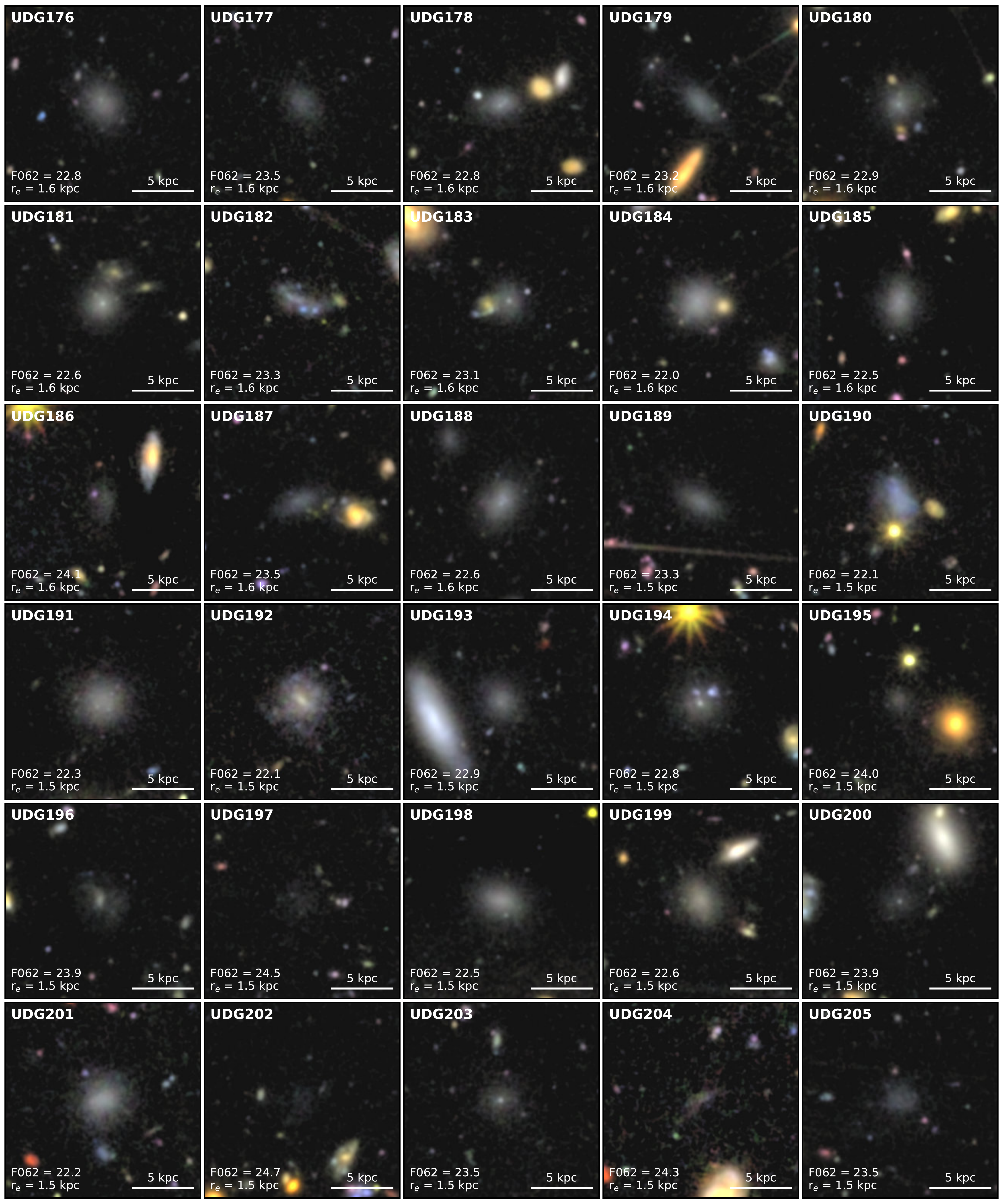}
\caption{(Continued)}
\end{figure*}

\begin{figure*}
\addtocounter{figure}{-1}
\centering
\includegraphics[width=0.93\textwidth]{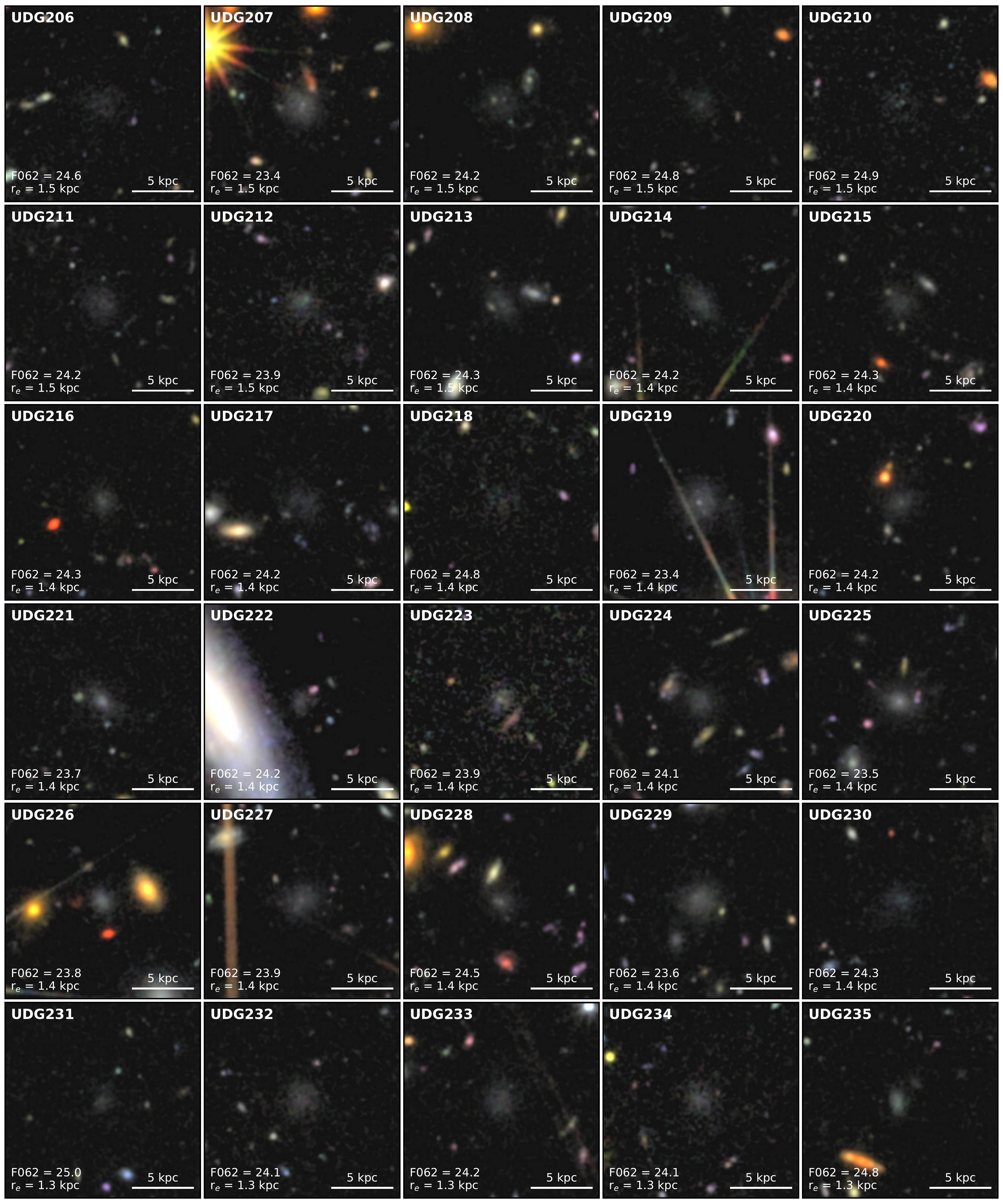}
\caption{(Continued)}
\end{figure*}

\begin{figure*}
\addtocounter{figure}{-1}
\centering
\includegraphics[width=0.93\textwidth]{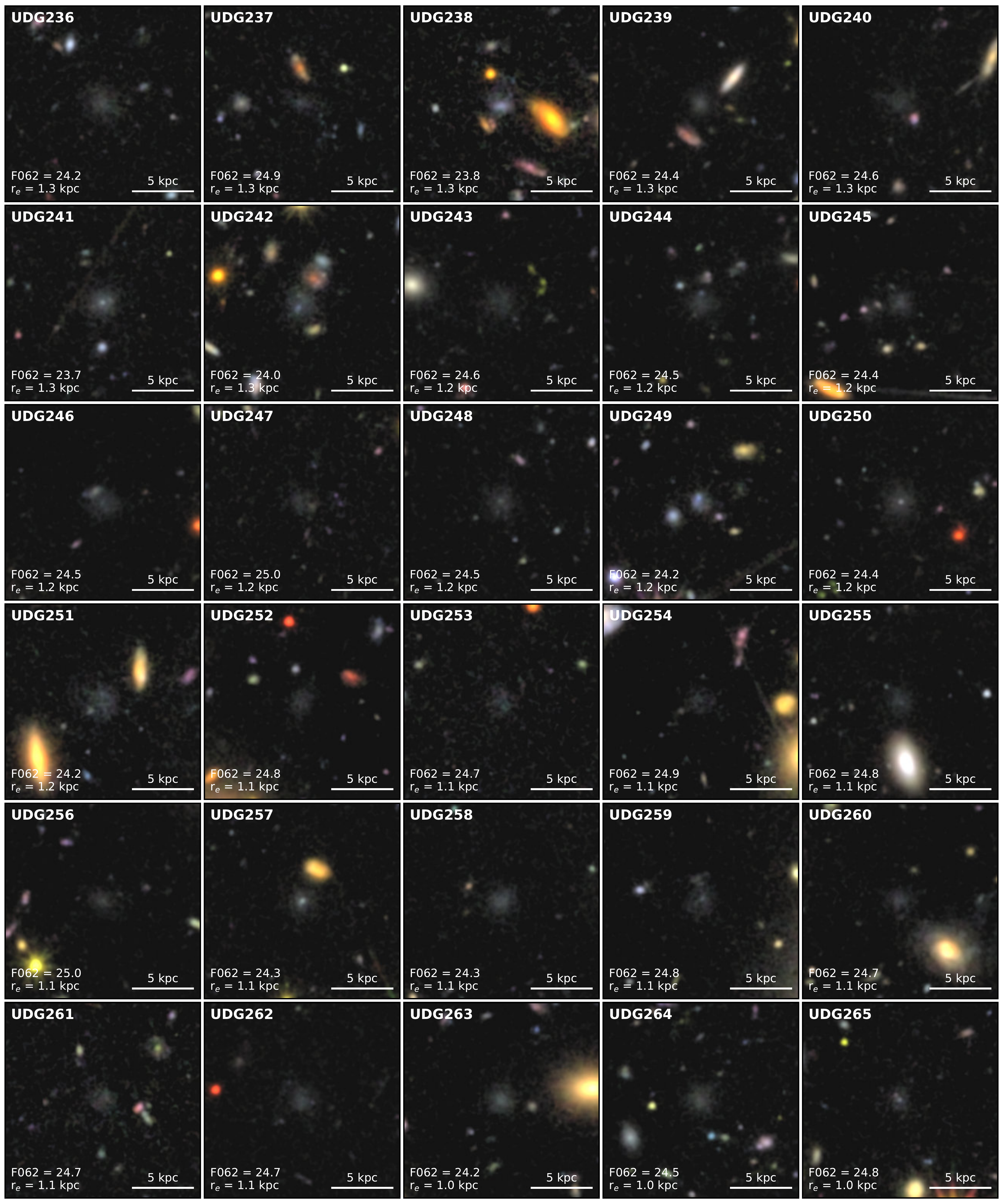}
\caption{(Continued)}
\end{figure*}

\begin{figure*}
\addtocounter{figure}{-1}
\centering
\includegraphics[width=0.93\textwidth]{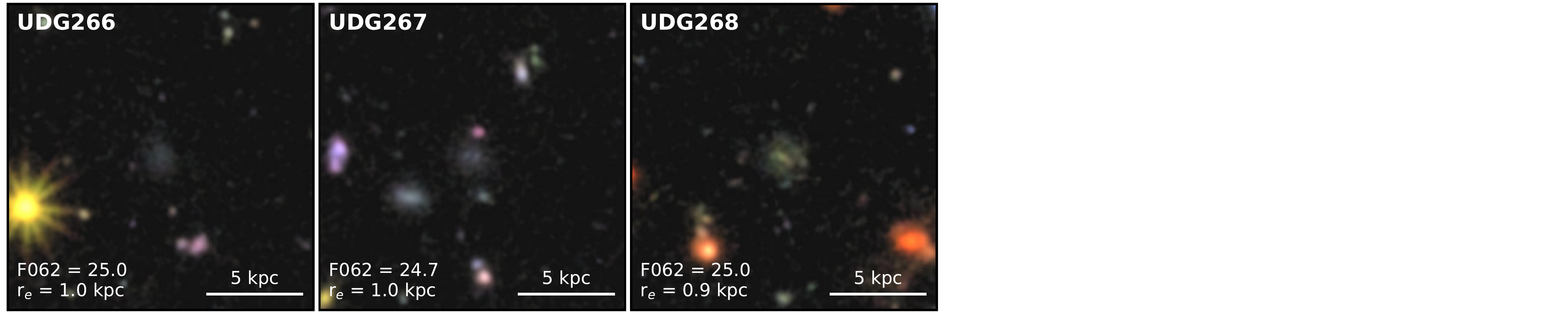}
\caption{(Continued)}
\end{figure*}

\end{document}